\pdfoutput=1
\documentclass[journal]{IEEEtran}

\usepackage{amsmath,amssymb,amsfonts,amsthm}
\usepackage{graphicx}
\usepackage{braket}
\usepackage{url}
\usepackage{cite}
\usepackage{xcolor}
\usepackage[colorlinks,allcolors=blue!60!black]{hyperref}
\usepackage{subcaption}
\usepackage{algorithm}
\usepackage{algpseudocode}
\usepackage[T1]{fontenc}
\usepackage{booktabs}
\usepackage{times}
\usepackage{caption}
\usepackage{placeins}

\newtheorem{theorem}{Theorem}

\newtheorem{definition}{Definition}
\newtheorem{remark}{Remark}

\newcommand{\fgplot}[8]{%
  {\fontsize{#8}{\dimexpr#8pt*6/5\relax}\selectfont\bfseries #1}\\[0.2em]%
  \mbox{$\vcenter{\hbox{{\fontsize{#6}{#6}\selectfont\rotatebox[origin=c]{90}{#7}}}}\;%
        \vcenter{\hbox{\includegraphics[width=\dimexpr#4-1em\relax, trim=#5, clip]{#2}}}$}\\[0.1em]%
  {\fontsize{#6}{#6}\selectfont #3}%
}

\begin{document}

\title{GPU-Based Sieving-GRAND for qLDPC Codes}

\author{Carolina~Boavida$^{1,2,6}$,
Oscar~Ferraz$^{1}$,~\IEEEmembership{Member,~IEEE},
Francisco~A.~Monteiro$^{1,3}$,~\IEEEmembership{Senior Member,~IEEE},
Francisco~L\'azaro$^{6}$,~\IEEEmembership{Senior Member,~IEEE},
Marco~Gomes$^{1,2}$,~\IEEEmembership{Senior Member,~IEEE},
Vitor~Silva$^{1,2}$,
Jorge~Lobo$^{2,4}$,~\IEEEmembership{Senior Member,~IEEE},
Gabriel~Falcao$^{1,2,5}$,~\IEEEmembership{Senior Member,~IEEE},
and~Bruno~Coutinho$^{1,6,7}$%
\thanks{$^{1}$Instituto de Telecomunica\c{c}\~oes, Portugal. $^{2}$Department of Electrical and Computer Engineering, University of Coimbra, 3030-290 Coimbra, Portugal. $^{3}$ISCTE -- Instituto Universit\'ario de Lisboa, 1649-026 Lisbon, Portugal. $^{4}$Institute of Systems and Robotics (ISR-UC), University of Coimbra, 3030-290 Coimbra, Portugal. $^{5}$New York University Abu Dhabi, UAE. $^{6}$Institute of Communications and Navigation, German Aerospace Center, 82234 We{\ss}ling, Germany. $^{7}$Computer Science Department, University of Minho, 4710-057 Braga, Portugal.}%
\thanks{Corresponding author: Francisco A. Monteiro (email: francisco.monteiro@lx.it.pt).}%
\thanks{This work is funded by national funds through FCT – Fundação para a Ciência e a Tecnologia, I.P., and, when eligible, co-funded by EU funds under project/support UID/50008/2025 – Instituto de Telecomunicações, with DOI identifier \url{https://doi.org/10.54499/UID/50008/2025}. Carolina Boavida was supported by an FCT scholarship through project Q-BET, funded by national funds with DOI identifier \url{https://doi.org/10.54499/2023.14860.PEX}. This work is also funded by the German Aerospace Center (Deutsches Zentrum für Luft- und Raumfahrt, DLR), Germany.}}

\markboth{Boavida \MakeLowercase{\textit{et al.}}: GPU-Based Sieving-GRAND for qLDPC Codes}%
{Boavida \MakeLowercase{\textit{et al.}}: GPU-Based Sieving-GRAND for qLDPC Codes}

\maketitle

\begin{abstract}
Quantum low-density parity-check (qLDPC) codes promise lower physical-qubit overhead than surface codes, but their decoding remains a central bottleneck for fault-tolerant quantum computation. Iterative decoders, such as belief propagation (BP), are limited by short cycles and irregular structure, which motivates interest in search-based alternatives. This work presents a low-latency GPU-accelerated implementation of Sieving Guessing Random Additive Noise Decoding (Sieving-GRAND), a search-based method originally proposed for classical low-density parity-check codes, which is here adapted to decode IBM's bivariate bicycle quantum codes under code-capacity and circuit-level noise models. The decoder exploits the sparse structure of the parity-check matrix through a column scoring rule that incrementally admits candidate error positions into the search set. Adapting Sieving-GRAND to circuit-level noise amounts to extending it to irregular LDPC codes. This is done via an offset correction and a likelihood ratio criterion applied to the columns. The proposed decoder is compared with standard decoders, including a search-based decoder and BP and its variants, across five qLDPC matrices ranging from 72 to 784 physical qubits. Under code-capacity noise, the proposed decoders achieve a logical error rate (LER) that is competitive with that of the BP-based decoders and, in some cases, lower. Decoding times are consistently up to two orders of magnitude lower. Under circuit-level noise, our approach maintains a similar speed advantage at the cost of a higher LER. The likelihood ratio criterion reduces this gap at a decoding time below that of the reference decoders.
\end{abstract}

\begin{IEEEkeywords}
Graphics processing unit acceleration, guessing random additive noise decoding, quantum error correction, quantum low-density parity-check codes, syndrome decoding.
\end{IEEEkeywords}

\section{Introduction}

Fault-tolerant quantum computing~\cite{nielsen_chuang_2010, devitt2013quantum}, needed to run large-scale quantum algorithms~\cite{harrow_hassidim_lloyd_2009, moutinho_2024, aspuru_guzik_2005, farhi_qaoa_2014, shor_1997, rebentrost_2014, berry_2017}, requires quantum error correction (QEC). However, the associated decoding must be accurate enough to suppress logical errors and fast enough to keep pace with repeated syndrome-extraction cycles. Although recent hardware advances have moved the field beyond demonstrations of isolated quantum operations~\cite{acharya_quantum_2025}, physical qubits remain vulnerable to decoherence, imperfect state preparation, gate and measurement errors, crosstalk, and other noise sources~\cite{nielsen_chuang_2010, devitt2013quantum}. Because quantum states cannot be copied or directly inspected without disturbance~\cite{nielsen_chuang_2010, wootters_zurek_1982}, these errors accumulate as circuits become deeper and larger, making QEC essential for reliable large-scale computation~\cite{devitt2013quantum, acharya_quantum_2025}. QEC encodes logical information across multiple physical qubits so that errors can be detected indirectly through redundant measurements~\cite{nielsen_chuang_2010, devitt2013quantum}; however, this protection introduces substantial hardware and classical-processing overhead. Surface codes are a leading approach because of their local structure and favorable thresholds~\cite{fowler2012surface, fowler2009high}, but their low encoding rate can require many physical qubits per logical qubit. Quantum low-density parity-check (qLDPC) codes offer a promising alternative with lower overhead through sparse stabilizer structures and potentially higher encoding rates~\cite{breuckmann_eberhardt_2021, Bravyi_2024}, yet their practical use depends on decoders that can operate with both low logical error rates and ultralow latency. In particular, bivariate bicycle codes have demonstrated that favorable logical-code parameters may be obtained using substantially fewer physical qubits than comparable surface-code implementations~\cite{Bravyi_2024}.

Nevertheless, reducing quantum-hardware overhead alone is insufficient. QEC also introduces a demanding ultralow-latency decoding problem. Fault-tolerant quantum computers repeatedly perform syndrome extraction throughout the execution of a quantum circuit, continuously producing classical measurement data that must be interpreted by a decoder~\cite{devitt2013quantum, acharya_quantum_2025}. Decoding must identify a suitable correction with both high accuracy and sufficiently low latency to keep pace with the QEC cycle. Google Quantum AI reported real-time decoding of surface codes with an average decoding latency of \(63\,\mu\mathrm{s}\) while executing up to one million QEC cycles~\cite{acharya_quantum_2025}. Recent work has demonstrated that commodity graphics processing units (GPUs) can substantially accelerate qLDPC syndrome decoding, achieving decoding latencies below that \(63\,\mu\mathrm{s}\) benchmark~\cite{Asilomar_2025}.

The latency requirement is particularly important for qLDPC codes. Their sparse parity-check matrices provide attractive scaling properties, but the associated decoding problem remains computationally challenging~\cite{breuckmann_eberhardt_2021, IEEE_BITS_2026}. As the code size increases, the number of possible physical error configurations increases rapidly, and the decoder must identify a correction consistent with the measured syndrome while accounting for the degeneracy inherent to quantum codes. The central problem addressed in this work is decoding qLDPC codes with a latency compatible with the QEC cycle while keeping logical error rates close to those of state-of-the-art decoders.

Among the most widely investigated qLDPC decoding approaches are belief propagation (BP) and related message-passing methods, which naturally exploit the sparse structure of the parity-check matrices~\cite{roffeDecodingQuantumLDPC2020, Asilomar_2025}. However, in the quantum setting, short cycles in the Tanner graph and code degeneracy can degrade their performance, motivating enhanced approaches such as BP combined with ordered statistics decoding (BP+OSD)~\cite{panteleevDegenerateQuantumLDPC2021, roffeDecodingQuantumLDPC2020} and other modified BP schemes~\cite{mullerImprovedBeliefPropagation2025}. These approaches recover accuracy by adding post-processing or further iterations, such as the Gaussian elimination in OSD, which is costly and largely sequential. In this work, standard BP, BP+OSD, and Relay-BP are therefore considered as reference decoders for assessing both the logical error performance and the computational behavior of the proposed approach. The search-based Tesseract decoder~\cite{aghababaiebeni2025tesseract} is also used as a reference.

An alternative decoding paradigm is provided by guessing random additive noise decoding (GRAND)~\cite{Duffy_Medard_TIT_2019, An_TCom_2022, Arslan-IJSSC-2025}, which approaches decoding from the noise side: rather than directly estimating the transmitted codeword or iteratively propagating beliefs, GRAND searches through candidate error patterns in likelihood order until it identifies one compatible with the measured syndrome. However, a full search is impractical for qLDPC codes, since the number of candidate patterns grows combinatorially with the code length. Sieving-GRAND adapts this principle to reduce the effective search space by using the parity-check matrix and the measured syndrome, filtering candidate error positions and prioritizing patterns more likely to explain the observed syndrome~\cite{Sieving_OJCOMS_2026}. The resulting search, however, remains combinatorial: the number of candidates rapidly increases with both code size and the maximum error weight considered. Like Tesseract, Sieving-GRAND also searches for the error pattern rather than propagating beliefs, which allows a direct comparison between two search-based approaches.

This remaining combinatorial structure simultaneously represents the main computational limitation of Sieving-GRAND and an opportunity for hardware acceleration. Since different candidate error patterns can be evaluated largely independently, the search naturally exposes substantial fine-grained parallelism. We exploit this property by mapping the computationally intensive stages of Sieving-GRAND onto GPUs~\cite{hwu2009programming, wen2011gpu}, allowing many candidate patterns to be generated and evaluated concurrently rather than sequentially~\cite{falcao2012portable, falcao2010massively}. The candidate search uses one GPU thread per candidate. The column scores that filter the candidate positions are also computed in parallel, with one thread per column. This parallelism in both stages is the main reason for choosing Sieving-GRAND for a GPU implementation.

The workload, however, varies strongly from shot to shot. The number of candidates increases combinatorially with the size of the filtered set and with the error weight searched. For small searches, the GPU launch overhead dominates and the CPU is faster. The decoder therefore distributes the work between the CPU and the GPU according to the size of each search. On the largest code considered, this hybrid scheme is up to three orders of magnitude faster than a CPU-only search, and its decoding time is up to two orders of magnitude lower than that of the BP-based references.

The decoder is first characterized under a code-capacity noise model and subsequently extended to circuit-level noise, where faults can arise not only in data qubits but also in the operations involved in syndrome extraction. In this setting, the parity-check matrix becomes irregular, which requires adapting the Sieving-GRAND filtering rule. Sieving also has a structural limitation that affects both settings. When columns have low weight, other error columns can cancel the 1s of an error column, leaving no trace in the syndrome. We call this effect column ghosting and show that, for the IBM codes, it requires at least four errors.

The \textbf{main contributions} of this work are as follows:

\begin{itemize}
    \item \textbf{A heterogeneous CPU/GPU Sieving-GRAND decoder} for qLDPC codes, with CUDA kernels for column scoring and candidate search, a dispatch between CPU and GPU according to the size of the search, and phase-ordering and near-ML variants that trade decoding latency against logical error performance.
    \item \textbf{An analysis and extension of the Sieving-GRAND selection rule}, including a necessary condition for column ghosting, under which the true error cannot be reached, and a generalization to irregular parity-check matrices based on a likelihood ratio, which enables decoding on circuit-level detector error models.
    \item A comprehensive \textbf{evaluation under code-capacity and circuit-level noise}, including comparisons against representative BP-family decoders and the search-based Tesseract decoder in terms of decoding time and logical error rate.
\end{itemize}

\section{Preliminaries}

Most quantum error-correcting codes can be described within the stabilizer formalism, in which encoded states are defined as those left unchanged by a set of commuting Pauli operators, or stabilizer generators~\cite{gottesman_stabilizer_thesis_1997,nielsen_chuang_2010}. These operators play the role of parity checks: a $-1$ measurement outcome indicates a violated stabilizer, and the set of such violations forms the error syndrome. A direct consequence of the stabilizer formalism is that different physical error patterns can produce the same syndrome, and some of these may have the same effect on the encoded logical state; this property, known as \emph{degeneracy}, is one of the main differences between classical and quantum decoding~\cite{gottesman_stabilizer_thesis_1997}. A decoder can therefore succeed with a residual error $\boldsymbol{\delta} = \mathbf{e} \oplus \hat{\mathbf{e}}$ that is not zero, as long as $\boldsymbol{\delta}$ lies in the stabilizer group; a residual error that produces zero syndrome but is not a stabilizer corresponds instead to a logical failure.

Calderbank--Shor--Steane (CSS) codes~\cite{calderbank_shor_1996,steane_1996} are a widely used subclass in which $X$-type and $Z$-type errors are treated separately. This lets the decoding problem be expressed with a binary parity-check matrix of block-diagonal form,
\begin{equation}
\mathbf{H}=\begin{bmatrix} \mathbf{H}_X & \mathbf{0} \\ \mathbf{0} & \mathbf{H}_Z \end{bmatrix},
\end{equation}
where $\mathbf{H}_X$ and $\mathbf{H}_Z$ are each analogous to a classical linear-code parity-check matrix. The matrix $\mathbf{H}$ acts on an error vector that stacks the $Z$- and $X$-type components, $\mathbf{e}=(\mathbf{e}_Z, \mathbf{e}_X)$, where $\mathbf{e}_Z$ and $\mathbf{e}_X$ record, qubit by qubit, whether a $Z$- or an $X$-type error occurred. With this block structure, $\mathbf{H}_X$ detects only the $Z$-type errors $\mathbf{e}_Z$ and $\mathbf{H}_Z$ only the $X$-type errors $\mathbf{e}_X$. Within each block, rows correspond to stabilizer checks and columns to qubits. A valid CSS code must satisfy the commutativity condition $\mathbf{H}_X \mathbf{H}_Z^{T} = \mathbf{0}$, where the matrix product is computed over $\mathrm{GF}(2)$. For a $Z$-type error vector $\mathbf{e}_Z$, the syndrome is given by $\mathbf{s}_X = \mathbf{H}_X\mathbf{e}_Z^T$, with the matrix product computed over $\mathrm{GF}(2)$. Analogously, for $X$-type errors, $\mathbf{s}_Z = \mathbf{H}_Z\mathbf{e}_X^T$. Thus, the syndrome depends only on the error, $\mathbf{s} = \mathbf{H}\mathbf{e}^T$, rather than on the transmitted codeword. Ideally, one looks for high-rate codes in which the distance associated with both $\mathbf{H}_X$ and $\mathbf{H}_Z$ is large, but finding good codes that also satisfy the commutativity condition has proven far from trivial.

The surface code was the first popular proposal for such a code; owing to its two-dimensional, geometrically local structure, high error threshold, and compatibility with existing hardware layouts~\cite{acharya_quantum_2025}, it has so far been the most established route to fault-tolerant quantum computation. However, the surface code suffers from a fundamental limitation. A code is said to be ``good'' if both its distance and its number of logical qubits grow linearly with the number of physical qubits, which in the asymptotic limit yields a finite rate at an arbitrarily large distance. Surface codes are not, and cannot be made into, ``good'' codes, and even in the finite-size regime, their encoding rate remains low \cite{breuckmann_eberhardt_2021}. Whether ``good'' quantum codes exist at all was an open question until 2021, when Panteleev and Kalachev proved the existence of asymptotically good quantum LDPC codes~\cite{panteleevKalachevGoodQLDPC2022} (independently, around the same time, Leverrier and Z\'emor gave a second construction via quantum Tanner codes~\cite{leverrierZemorQuantumTanner2022}). This result has spurred growing industry interest in quantum LDPC codes as a path to fault tolerance with lower overhead, exemplified by IBM's roadmap toward large-scale fault-tolerant quantum computing built on bivariate-bicycle qLDPC codes~\cite{Bravyi_2024,ibmFTQCRoadmap2025}.

\subsection{Reference Decoders: BP, BP+OSD, and Relay-BP}

Belief propagation (BP) belongs to the group of inference-based decoders. It is an iterative message-passing decoder that, in classical error correction, operates on the Tanner graph of the parity-check matrix, exchanging reliability information between variable nodes (error positions) and check nodes (syndrome bits) until a hard decision compatible with the syndrome is produced or a maximum number of iterations is reached~\cite{mackay_1999,yaoBeliefPropagation2024}. Standard BP is inexpensive since its updates are local and parallelizable, but its performance can be degraded by short cycles or irregularities in the Tanner graph~\cite{mullerImprovedBeliefPropagation2025}.

Recall that in QEC, the decoder cannot access the qubits of the possibly corrupted codeword; therefore, soft metrics cannot be read from the qubits. Rather, the decoder can access only the syndrome values. 
Moreover, in the quantum realm, BP faces two additional difficulties beyond those found in the classical case. First, the Tanner graphs of quantum parity-check matrices, like those of surface and BB codes, tend to contain short cycles~\cite{breuckmann_eberhardt_2021,mullerImprovedBeliefPropagation2025}, and such cycles correlate messages that standard BP treats as independent and slow or prevent convergence. Second, under circuit-level noise, errors arise from faulty gates rather than from data qubits alone, so what matters for decoding is which detectors each fault triggers, not $\mathbf{H}$. Decoding must therefore target the detector error model (DEM) matrix, described in detail in Section~\ref{sec:noise_models}. Because the DEM matrix is generally far less regular than $\mathbf{H}$, it makes inference-based decoding even harder beyond the short-cycle issue already noted~\cite{gidney2021stim,derks2024detector_error_models}.

BP+OSD~\cite{panteleevDegenerateQuantumLDPC2021} was designed to deal with the short-cycle problem in surface codes but is also relevant to qLDPC codes for the same reason. It resolves the convergence problem with a computationally demanding post-processing stage: when BP does not converge, error positions are ranked by final reliability, and additional candidates are constructed and tested from the least reliable positions \cite{Dorsch_1974, Fossorier_Lin_1995}. Relay-BP~\cite{mullerImprovedBeliefPropagation2025} was designed to address not only the convergence problems that quantum LDPC codes face due to short cycles, but also circuit-level noise. It runs a sequence of modified BP passes (``relay legs'') with node-dependent memory strengths, carrying beliefs forward between legs to reduce oscillations and break symmetries without requiring OSD post-processing. It is faster than BP+OSD but significantly slower than standard BP. Recently, soft-output GRAND has been shown to considerably outperform both BP+OSD and Relay-BP~\cite{Medard_PhyRev-A2026}.

\subsection{Search-Based Decoders}

To overcome the convergence issues associated with inference-based decoders for quantum error correction, different search-based decoders have been proposed. Guessing random additive noise decoding (GRAND) is a universal decoder that reframes decoding as guessing the noise rather than the codeword: candidate error patterns $\hat{\mathbf{e}}$ are generated in decreasing order of likelihood and tested against the syndrome condition $\mathbf{H}\hat{\mathbf{e}}^{T} = \mathbf{s}$ over $\mathrm{GF}(2)$ until a match is found~\cite{Duffy_Medard_TIT_2019,Sieving_OJCOMS_2026}. Searching over all patterns up to weight $w_{\max}$ among $n$ positions requires testing a number of candidates equal to the sum of all $w$-combinations of $n$ for $w$ from $0$ to $w_{\max}$, which grows quickly even for moderate $n$ and $w_{\max}$. However, given modern hardware, GRAND can decode random codes relatively fast for short codes and small error probabilities, even though such codes are known to be capacity-achieving but historically extremely difficult to decode \cite{Duffy_Medard_TIT_2019, Medard_Ma_2025}. This idea was later translated to the quantum setting, where GRAND was adapted to decode quantum random codes under both code-capacity~\cite{Cruz_2023} and circuit-level noise~\cite{Cruz_2025}, and further extended to entanglement purification by exploiting the connection between purification and error correction~\cite{roque_2024}. 

A more recent search-based decoder, Tesseract, uses a different approach: it performs a tree search guided by a priority queue that ranks errors using a heuristic combining syndrome information with error probabilities~\cite{aghababaiebeni2025tesseract}. Unfortunately, Tesseract heavily depends on the priority queue, which makes parallelization difficult to implement. In this work, Tesseract is used as a search-based reference decoder.

A largely constrained approach, dubbed Sieving-GRAND \cite{Sieving_OJCOMS_2026}, has recently been proposed. It shares some similarities with Tesseract: it is likewise tailored to LDPC codes and uses syndrome information to find the right pattern efficiently. Most importantly, as we show in this work, it can be implemented on a GPU to decode IBM's qLDPC codes faster than Relay-BP, at the cost of a slight loss of performance for code-capacity noise and a more substantial loss of performance for circuit-level noise.

\section{Noise Models}\label{sec:noise_models}

Consider a quantum error-correcting code that encodes $k$ logical qubits into $n$ data qubits, with ancilla qubits used to measure the stabilizers. Each qubit $|\psi_i\rangle$ can be in a superposition of the states $0$ and $1$, defined as

\begin{equation}
|\psi_i\rangle=a_i|0\rangle+b_i|1\rangle ,
\end{equation}
where $a_i,b_i \in \mathbb{C}$ satisfy $|a_i|^2+|b_i|^2=1$. A single qubit can suffer three distinct types of error, described by the Pauli operators $\mathbf{X}$, $\mathbf{Y}$, and $\mathbf{Z}$, which in the computational basis $\{|0\rangle,|1\rangle\}$ are given by

\begin{equation}
\mathbf{X}=\begin{pmatrix}0&1\\1&0\end{pmatrix},\;\;
\mathbf{Y}=\begin{pmatrix}0&-i\\i&0\end{pmatrix},\;\;
\mathbf{Z}=\begin{pmatrix}1&0\\0&-1\end{pmatrix}.
\end{equation}

The operator $\mathbf{X}$ swaps the basis states and is therefore called a bit-flip error. The operator $\mathbf{Z}$ leaves $|0\rangle$ unchanged but attaches a $-1$ phase to $|1\rangle$ and is called a phase-flip error. The operator $\mathbf{Y}$ combines both effects, $\mathbf{Y}|0\rangle=i|1\rangle$ and $\mathbf{Y}|1\rangle=-i|0\rangle$, so it can be interpreted as a simultaneous bit flip and phase flip~\cite[Ch.~10]{nielsen_chuang_2010}. Together with the identity $\mathbf{I}$, which represents the absence of an error, these operators form a basis in which any single-qubit error can be written.

\subsection{Code-Capacity Model}

The code-capacity model assumes that only the data qubits are affected: each data qubit undergoes an $\mathbf{X}$, $\mathbf{Y}$, or $\mathbf{Z}$ error with probability $p/3$, while the ancilla qubits remain error-free \cite{dennis_2002}. The measured syndrome then exactly reflects the parity checks violated, as described by the parity-check matrix $\mathbf{H}$, and we decode $\mathbf{H}_X$ and $\mathbf{H}_Z$ independently.

\subsection{Circuit-Level Model}

\begin{figure}[!t]
    \centering
    \includegraphics[width=\columnwidth]{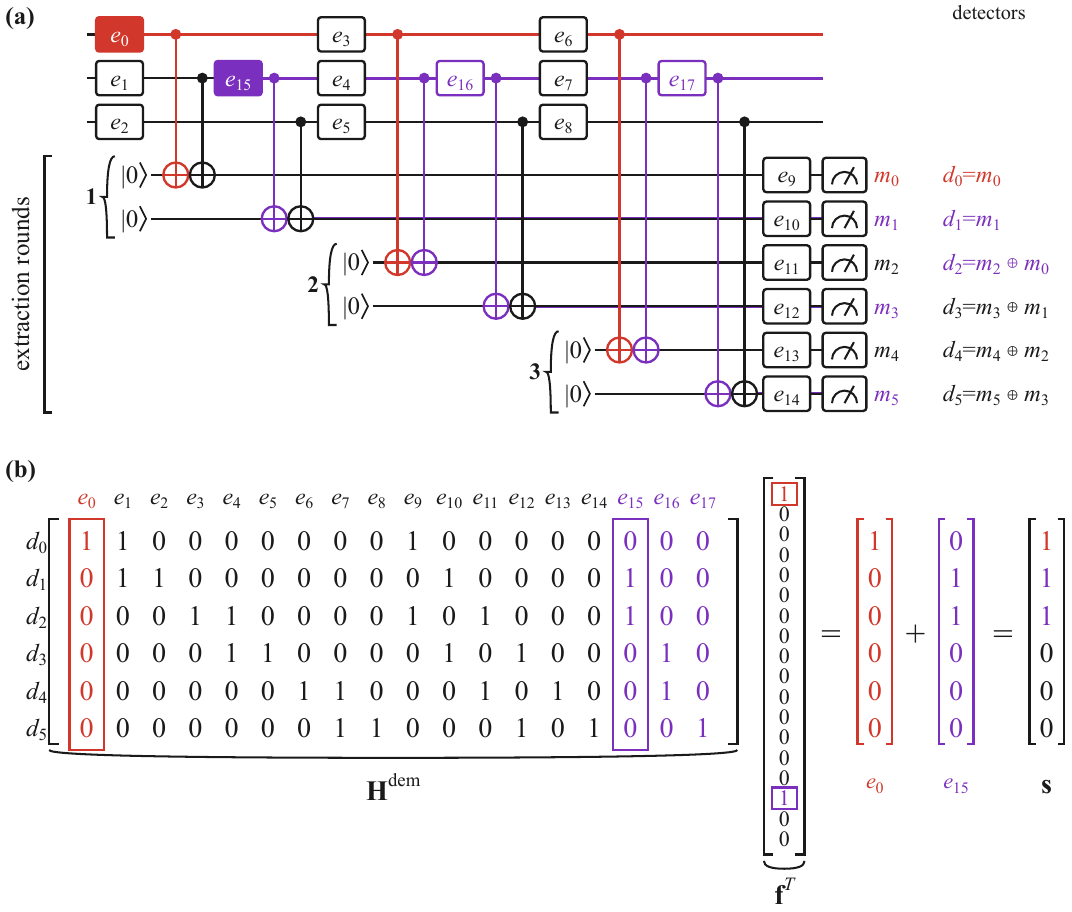}
    \caption{Circuit-level noise for a repetition code ($n=3, k=1, n-k=2$) with three syndrome-extraction rounds, so the syndrome has $2\times3=6$ detectors, and a fault event $e_i$ can occur at any circuit location; for simplicity, only bit-flip errors are considered. (a) Each round measures the two checks, producing a total of six measurements $m_0,\dots,m_5$. Following the standard circuit-level convention, the detectors are defined as the measurement-value differences between rounds in each check, $d_j = m_j \oplus m_{j-2}$, with $d_0=m_0$ and $d_1=m_1$ in the first round. Red and purple boxes mark two different bit-flip errors. $e_0$, marked in red, is an ordinary bit-flip error on $q_0$ that triggers detector $d_0$. The purple error $e_{15}$ is a hook error, meaning that it occurs during syndrome extraction. It flips two detectors in different rounds, $d_1$ and $d_2$, and cannot be corrected using a single round of syndrome extraction. (b) Corresponding detector error model: each column of $\mathbf{H}^{\mathrm{dem}}$ is the detector ``fingerprint'' of a fault event. The fault vector $\mathbf{f}$ selects the active events, and $\mathbf{s} = \mathbf{H}^{\mathrm{dem}} \mathbf{f}^{T} \pmod 2$ is the resulting syndrome. Here $\mathbf{f}$ activates the ordinary error $e_0$ and the hook error $e_{15}$, marked in red and purple, so $\mathbf{s}$ equals the sum of their columns, $(1,1,1,0,0,0)^{T}$.}
    \label{fig:cln-dem-example}
\end{figure}
A more accurate description of the error mechanisms in a quantum computer is obtained at the circuit level~\cite{fowler2012surface, gidney_honeycomb_2021}, where faults can occur in any of the physical operations the device performs, including state preparation, gate operations, and measurements, and then propagate through the circuit. Figure~\ref{fig:cln-dem-example}(a) illustrates this for a simple repetition code with three syndrome-extraction rounds, where we model preparation errors before each gate and measurement errors, all as bit flips. Hook errors are errors that occur during syndrome extraction. The propagation is shown in red for the ordinary bit flip $e_0$, a preparation error on the first qubit, and in purple for the hook error $e_{15}$, which occurs between the first and third CNOT gates. Ordinary errors can be found and detected in each round using the parity-check matrix, but hook errors and others cannot: they require multiple rounds to be detected, together with a more sophisticated mapping from errors to error signatures (i.e., the syndrome of an extended parity-check matrix).  

The DEM provides a formal framework for describing such associations~\cite{gidney2021stim, derks2024detector_error_models}. Each fault event is associated with the set of detectors it triggers, where a detector is a syndrome bit, and these associations are collected as the columns of a matrix $\mathbf{H}^{\mathrm{dem}}$. This matrix can be seen as a generalization of the parity-check matrix $\mathbf{H}$: under the code-capacity model, the two coincide, but they differ once circuit-level faults are introduced.
The difference lies in what the columns represent. In the code-capacity model, each column of $\mathbf{H}$ corresponds to an error on a single qubit, whereas each column of $\mathbf{H}^{\mathrm{dem}}$ corresponds to a fault event in the syndrome-extraction circuit, which is not necessarily tied to a single qubit. As mentioned above, such a fault can affect several qubits at once and arise at any point in the circuit, even in the middle of an extraction round. Thus, in general, its detector signature can differ from that of any single-qubit error in the code-capacity model. This signature forms one column of $\mathbf{H}^{\mathrm{dem}}$, and decoding amounts to finding a fault-event vector $\hat{\mathbf{f}}$ whose signature reproduces the observed syndrome $\mathbf{s}$,
\begin{equation}
    \mathbf{H}^{\mathrm{dem}}\,\hat{\mathbf{f}}^{T} = \mathbf{s} .
\end{equation}

An illustrative example of $\mathbf{H}^{\mathrm{dem}}$, $\mathbf{f}$, and $\mathbf{s}$ is shown in Figure~\ref{fig:cln-dem-example}(b).

The DEMs used in this work were generated with Stim, a fast stabilizer-circuit simulator that tracks each fault event, its propagation through the circuit, and its effect on the logical state~\cite{gidney2021stim}. For these experiments, we adopt the standard circuit-level noise model, in which one- and two-qubit gates are followed by their respective one- and two-qubit depolarizing channels, and both state-preparation and measurement operations are faulty, all with probability $p$, while idling qubits are subject to depolarizing noise with probability $p/10$~\cite{acharya_quantum_2025}. Since the syndrome measurements are themselves faulty, fault tolerance requires repeating them, which effectively forms a repetition code in time~\cite{fowler2012surface}. Repeating the extraction over $d$ rounds has become the standard approach in the literature, as it guarantees that the temporal code has the same distance as the spatial one. In this work, we follow this convention and consider $d$ rounds of syndrome extraction, followed by a final round of noisy data-qubit measurements in the $Z$ basis ($X$ basis for the $X$-memory circuit) from which the logical information is extracted.
As in the code-capacity case, the $X$ and $Z$ components of the stabilizer measurements are decoded independently, each on its own detector error model, $\mathbf{H}^{\mathrm{dem}}_X$ and $\mathbf{H}^{\mathrm{dem}}_Z$, as produced by the separate $X$- and $Z$-memory circuits in Stim.

In summary, the error decoding system comprises three layers: the structure of the error-correcting code, the extended parity-check matrix $\mathbf{H}^{\mathrm{dem}}$, and the repeated syndrome computation.

\section{Sieving-GRAND}
\label{sec:s_grand}

\subsection{Historical Context}

The concepts presently known as noise-guessing decoding or guessing random additive noise decoding (GRAND) \cite{Duffy_Medard_TIT_2019} have their roots in the ideas behind the decoders in \cite{Dorsch_1974} and ordered statistics decoding (OSD)~\cite{Fossorier_Lin_1995}. Both approaches guide the order in which error patterns are tested, depending on the bit reliabilities. Both can attain maximum likelihood decoding (MLD) in classical communications. Another important development is guessing codeword decoding (GCD) \cite{Ma_2024}, which also achieves MLD. A comparison of the optimal operational regimes for OSD, GRAND, and GCD has recently been presented in \cite{Medard_Ma_2025}. The noise-guessing decoding approach has attracted much interest in classical wireless communications because of its inherent suitability for the short-blocklength regime and high-rate (moderate-redundancy) codes, which place less of a constraint on the available bandwidth \cite{An_TCom_2022, Chatzi_Mont_2023, Sorting_OJCOMS_2025}.

The noise-guessing approach has been extended to the quantum realm in \cite{Cruz_2023, Cruz_2025, roque_2024}. GPUs have also been used for traditional belief-propagation decoding of quantum LDPC codes \cite{Asilomar_2025}. 
In the recent paper \cite{Sieving_OJCOMS_2026}, the authors proposed three decoding techniques that reduce the decoding complexity of LDPC codes (Set-partitioning GRAND, Sieving-GRAND, and LC-GRAND). Sieving-GRAND applies only to LDPC codes, and in particular to regular or quasi-regular LDPC codes (those in which all columns of the parity-check matrix have the same number of ones). In the current work, Sieving-GRAND is applied to quasi-regular quantum LDPC (qLDPC) codes using a GPU. When error propagation in the quantum gates is considered, the parity-check matrices become those of an irregular qLDPC code, and Sieving-GRAND can no longer guarantee MLD performance. Therefore, a central contribution of this work is to extend the application of Sieving-GRAND to irregular LDPC matrices by applying a regularization over the $n$ columns of $\mathbf{H}$.

\subsection{Sieving-GRAND for Regular or Quasi-Regular LDPC Codes}
Sieving-GRAND is an iterative decoder that starts with one lightweight operation that correlates the syndrome column vector, $\mathbf{s}=\mathbf{H}\mathbf{e}$, with each column of $\mathbf{H}$:
\begin{equation}
\mathbf{\Sigma}= \mathbf{s}^{\mathsf{T}} \cdot \mathbf{H}.
\label{eq:sigma_product}
\end{equation}

The elements of $\mathbf{\Sigma}$ can be interpreted as counting the overlap between the support of the syndrome and the support of each column of $\mathbf{H}$. For column $j\in\{1,\dots,n\}$ with weight $w_j=\|\mathbf{H}(:,j)\|_1$, define
the overlap statistic
\begin{equation}
\Sigma(j) \;=\; \mathbf{s}^{T}\mathbf{H}(:,j) \;=\;
\bigl|\{f\in\mathrm{supp}(\mathbf{H}(:,j)) : s(f)=1\}\bigr|,
\label{eq:sigma}
\end{equation}
i.e., the number of rows where column $j$ has a $1$ \emph{and} the syndrome is flagged. The columns of $\mathbf{H}$ that are added in GF(2) to obtain the syndrome are called the \textit{active} columns, which are selected by the support of $\mathbf{e}$.

In \cite{Sieving_OJCOMS_2026}, $\mathbf{\Sigma}$ is named the \textit{sum-vector} because each of its elements $\Sigma(j)$ accounts for the number of 1s in the $j$-th column of $\mathbf{H}$ that are located in the ``flagged rows'' of $\mathbf{H}$. These are the rows of $\mathbf{H}$ that are associated with 1s in $\mathbf{s}$. The positions of the syndrome holding 1s are called the ``flagged positions'' of the syndrome.
In its simplest form, the sum value $\mathbf{\Sigma}(j)$ is a measure of the correlation between the syndrome and the $j$-th column of $\mathbf{H}$. This metric allows us to define subsets of columns of $\mathbf{H}$ that have the same sum value and correspond to subsets of the $n$ positions in a codeword. Then, the pool of positions where the errors might be, and which therefore need to be tested, is iteratively increased. At the $l$-th iteration, the set of positions in the candidate set is:
\begin{equation}
\mathcal{P}^{(l)}=\left\{\mathrm{pos}_j \;:\;
\Sigma(j) \ge w_{\text{th}}(l), \;
j \in \{1,\dots,n\}
\right\},
\label{eq:updated}
\end{equation}
\noindent where $w_{\text{th}}(l)$ is a threshold that starts with $w_{\text{th}}(1)=w_c$ and decreases by one unit at each iteration $l$: $w_{\text{th}}(l+1)=w_{\text{th}}(l)-1$ until it reaches a predefined minimum threshold value $w_{\text{th}_{\min}}$. In \cite{Sieving_OJCOMS_2026}, selecting $w_{\text{th}_{\min}}=1$ was considered sufficient to attain ML performance for regular and quasi-regular LDPC codes, while $w_{\text{th}_{\min}}>1$ yields a faster but suboptimal decoder. As shown in Section~\ref{subsec:ghosting}, this no longer holds for codes with very low column weight: a column can be ghosted, with $\Sigma(j)=0$, and is then only reached with $w_{\text{th}_{\min}}=0$, which amounts to a search over all $n$ positions. In this work, we use $w_{\text{th}_{\min}}=1$, accepting a small loss relative to ML in exchange for a much smaller search.
At iteration $l$, the error patterns are tested by running GRAND on the reduced set of positions $\mathcal{P}^{(l)}$, involving only $|\mathcal{L}|=\binom{|\mathcal{P}^{(l)}|}{w} \ll \binom{n}{w}$ candidate error patterns, as described in \cite{Sieving_OJCOMS_2026}.

While classical GRAND is proven to attain ML decoding \cite{Duffy_Medard_TIT_2019}, Sieving-GRAND retains this performance provided that no error pattern is lost in the full decoding process. The decoding technique merely limits the set of positions where the errors may lie, increasing that set as the iteration number progresses. However, the Sieving-GRAND presented in \cite{Sieving_OJCOMS_2026} relies on all columns having the same Hamming weight $w_c$. That is, it is only applicable to regular or quasi-regular LDPC codes, as this ensures that the statistics of the overlap between $\mathbf{s}$ and the columns of $\mathbf{H}$ are unbiased across positions.

In the present work, even though the original parity-check matrices of a qLDPC code are regular, the extended parity-check matrices that must be considered to incorporate the errors in decoding circuit gates represent an \textit{irregular} LDPC code. In this work, we generalize Sieving-GRAND for use with parity-check matrices associated with irregular LDPC codes. Moreover, given that the codes are very sparse and the column weight is very low ($w_c=3$), the Sieving-GRAND in \cite{Sieving_OJCOMS_2026} will no longer be able to find the ML error pattern because there can be zero overlap between the syndrome and an active column of $\mathbf{H}$. This phenomenon is called \textit{ghosting} of an active column, and it occurs when an active column's overlap with the syndrome is driven to zero by cancellations with other active columns. This event is structurally more probable for low column weights $w_j$.

\subsection{Column Ghosting}
\label{subsec:ghosting}
The effect of column ghosting can occur regardless of whether the LDPC code is regular, quasi-regular, or irregular. We start by recalling that the classical constructions of LDPC codes by Gallager and later by MacKay and Neal do not allow any two columns to overlap in more than one position. To facilitate the construction of \textit{short} LDPC codes, that rule is relaxed in \cite{Sieving_OJCOMS_2026} to a maximum of $v_{\max}=2$ overlaps. When the column weights $w_c$ are very low, an active column may have all its 1s canceled by other active columns, leaving no ``fingerprint'' in the syndrome.

\begin{definition}[Column ghosting]
An active column $j^\ast\in\mathcal{A}$ is said to be \emph{ghosted} if
$\Sigma(j^\ast)=0$.
\end{definition}

A ghosted column is statistically indistinguishable from a column that was never activated by the correct error pattern: it will not be admitted into the set of candidate positions, $\mathcal{P}^{(l)}$, at any iteration $l$ for which $w_\text{th}(l)\ge 1$, i.e., it is excluded from every iteration of Sieving-GRAND except a final iteration that considers columns with $\Sigma(j)=0$.

\begin{theorem}[Necessary condition for ghosting]
\label{thm:ghosting}
Let $\mathbf{H}$ be constructed such that any two columns overlap in at most
$v_{\max}$ rows. Let $\mathbf{e}$ be an error pattern of weight $w$ with
active column set $\mathcal{A}$, and let column $j^\ast\in\mathcal{A}$ have weight
$w_{j^\ast}$. If $j^\ast$ is ghosted, then
\begin{equation}
w \;\ge\; \left\lceil \frac{w_{j^\ast}}{v_{\max}} \right\rceil + 1.
\label{eq:ghost_bound}
\end{equation}
\end{theorem}

\begin{proof}
Fix a row $f\in\mathrm{supp}(\mathbf{H}(:,j^\ast))$. By definition of the syndrome, $s(f) = \bigoplus_{i\in\mathcal{A}} H(f,i)$, and since $H(f,j^\ast)=1$,
\begin{equation}
s(f) \;=\; 1 \oplus \bigoplus_{i\in\mathcal{A}\setminus\{j^\ast\}} H(f,i).
\end{equation}
Hence $s(f)=0$ if and only if an \emph{odd} number of the other $w-1$ active columns also have a $1$ in row $f$; in particular, this requires at least one such column. Ghosting column $j^\ast$ requires $s(f)=0$ simultaneously for \emph{every} one of the $w_{j^\ast}$ rows in $\mathrm{supp}(\mathbf{H}(:,j^\ast))$, so every such row must be hit by at least one other active column. Each of the $w-1$ other active columns can overlap column $j^\ast$ in at most $v_{\max}$ rows by construction, so the total number of incidences available to cover the $w_{j^\ast}$ rows of $j^\ast$ is at most $v_{\max}(w-1)$. Covering all $w_{j^\ast}$ rows therefore requires $v_{\max}(w-1)\ge w_{j^\ast}$, i.e., $w-1 \ge w_{j^\ast}/v_{\max}$, and since $w$ is an integer, $w-1\ge \lceil w_{j^\ast}/v_{\max}\rceil$, which completes the proof.
\end{proof}

\begin{remark}
\label{rem:tight}
The IBM qLDPC codes considered in this work have $v_{\max}=1$ and $w_{j^\ast}=w_c=3$. Thus, \eqref{eq:ghost_bound} gives $w\ge 4$, matching exactly the configuration in which three other active columns each overlap $j^\ast$ in one distinct row of its support, individually canceling all three of its ones.
\end{remark}

\textbf{Example:} Fig.~\ref{fig:ghost} illustrates the case mentioned in Remark~\ref{rem:tight}. The example is constructed assuming a quasi-regular code with $w_c=3$ and $v_{\max}=1$. We also consider an error pattern with $w=4$, therefore activating four columns with indices $\{j_1, j_2, j_3, j_4\}$. In Fig.~\ref{fig:ghost}, we consider a matrix $\mathbf{H}$ with $N=9$ rows and only the four activated columns.

In this example, one can see that the three 1s in the leftmost column will be canceled by 1s in the remaining three columns. This corresponds to the $w=\lceil w_c/v_{\max}\rceil+1=4$ boundary case of Theorem~\ref{thm:ghosting}. It shows that if Sieving-GRAND stops relaxing its threshold at $w_{th}\ge1$, meaning that it never explicitly tests columns with $\Sigma(j)=0$, it permanently misses the error position that activated the leftmost column.

\begin{figure}[ht]
\centering
\[
\left[\begin{array}{cccc}
1&1&0&0\\
1&0&1&0\\
1&0&0&1\\
0&1&0&0\\
0&1&0&0\\
0&0&1&0\\
0&0&1&0\\
0&0&0&1\\
0&0&0&1
\end{array}\right]
\qquad
\mathbf{s} \;=\;
\left[\begin{array}{c}
0\\0\\0\\1\\1\\1\\1\\1\\1
\end{array}\right]
\]
\begin{flalign*}
\mathbf{\Sigma} = \bigl[\;\boxed{0}\quad 2\quad 2\quad 2\;\bigr]
\end{flalign*}

\caption{Example of column ghosting for a code with $w_c=3$ and $v_{\max}=1$, considering $w=4$ errors in the error pattern. The matrix shown consists of the four activated columns of $\mathbf{H}$, with indices $\{j_1, j_2, j_3, j_4\}$. The syndrome vector and the sum vector are also shown. The boxed entry highlights $\Sigma(j_1)=0$, i.e., the sum associated with the active column that is ghosted, leaving none of its 1s ``imprinted'' in the syndrome.}
\label{fig:ghost}
\end{figure}

\subsection{Generalization of Sieving-GRAND to Irregular LDPC Codes}
Sieving-GRAND was proposed in \cite{Sieving_OJCOMS_2026} for regular or quasi-regular LDPC codes. In this work, Sieving-GRAND is initially applied to regular codes, given that the IBM codes in \cite{Bravyi_2024} are regular codes, i.e., they have a constant number of ones both in the columns and in the rows of their parity-check matrix $\mathbf{H}$. However, when considering gate error propagation, the extended parity-check matrices to be considered are neither regular nor quasi-regular. Sieving-GRAND can no longer ensure ML decoding under such conditions; however, given the particularly low density of the IBM codes, the very low complexity of Sieving-GRAND is still attractive despite a small performance loss.

We now remove the equal-column-weight assumption and generalize Sieving-GRAND so that it can be used fairly under those conditions. Note that, in the case of an irregular LDPC code, each of the $n$ columns of the parity-check matrix has a weight $w_j$, with $j=1, \dots, n$. In the case of regular or quasi-regular codes, $w_j=w_c$ for all $j$, which allows a common threshold $w_\text{th}$ to be used for all columns, starting at iteration $l=1$ with $w_\text{th}(1)=w_c$. In that case, the probability of the $w_c$ 1s in each column matching flagged positions in the syndrome (i.e., lying in one of the $F$ flagged rows) is the same in each column of $\mathbf{H}$. When the number of 1s varies, we can treat each column of $\mathbf{H}$ as a population of size $N$ with a binary property, where $N$ is the number of rows of $\mathbf{H}$ (or of $\mathbf{H}^{\mathrm{dem}}$ under circuit-level noise), with $K=w_j$ elements holding that property (being a 1). One can interpret the matching with the support of the syndrome ($|\operatorname{supp}(\mathbf{s})|=F$) as sampling that column with $F$ draws and counting how many elements in that sample hold the property. This sampling interpretation can be applied to all columns of $\mathbf{H}$. Therefore, the number of positive matches in each column, which corresponds to the sum $\Sigma(j)$, is exactly a hypergeometric random variable:
\begin{equation}
\Sigma(j) \;\sim\; \mathrm{Hypergeometric}(N, w_j, F).
\label{eq:hyper}
\end{equation}
The expectation $\mathbb{E}[\Sigma(j)] = w_jF/N$ directly depends on $w_j$, which explains why using $\Sigma(j)$ as a likelihood for the error positions, which is at the core of Sieving-GRAND, is biased toward heavy columns when unequal column weights are considered. In the following, we propose a simple and practical countermeasure to balance this effect by normalizing the column sums by the column weight. However, the optimal criterion to include positions in the pool of candidate positions at each iteration is more elaborate. It requires computing the upper-tail cumulative probability of the sum variable for each of the $n$ columns.
\begin{align}
T_j &= \Pr\bigl[y \ge \Sigma(j)\bigr] \;=\; \sum_{k=\Sigma(j)}^{\min(w_j,F)} \Pr(y=k),
\label{eq:pval_sum_both1}
\end{align}
\noindent where $y \sim \mathrm{Hypergeometric}(N,w_j,F)$. Therefore, \eqref{eq:pval_sum_both1} can be expressed as
\begin{align}
T_j = \sum_{k=\Sigma(j)}^{\min(w_j,F)} \frac{\dbinom{w_j}{k}\dbinom{N-w_j}{F-k}}{\dbinom{N}{F}}.
\label{eq:pval_sum_both2}
\end{align}

In the original Sieving-GRAND, the positions to be included at the $l$-th iteration are those with $\Sigma(j) \geq w_\text{th}(l)$, and $w_\text{th}(l)$ decreases by one unit at each iteration. In the case of an $\mathbf{H}$ with unequal weights, the inclusion criterion for position $j$ becomes $T_j\leq \alpha(l)$, for an increasing probability threshold $\alpha(l)$, i.e., progressively admitting columns with larger upper-tail probabilities. This replaces the absolute value of $\Sigma(j)$, which is biased toward admitting columns with larger $w_j$ early, by the probability $\Pr\bigl[y \ge \Sigma(j)\bigr]$ under the hypergeometric distribution of $y$.

A metric based on $T_j \leq \alpha(l)$ has, however, two limitations. The metric $T_j$ only measures how unlikely $\Sigma(j)$ is when column $j$ is not part of the error pattern and does not consider how likely the same value is when it is. In particular, 1s of column $j$ that do not match the syndrome are not penalized. It also ignores the prior probability of each fault, which differs from column to column in the detector error matrix.
 
The metric used in this work is the likelihood ratio between two hypotheses, $\mathcal{H}_0$: column $j$ is not part of the error, and $\mathcal{H}_1$: column $j$ is part of the error. Under $\mathcal{H}_0$, $\Sigma(j)$ follows \eqref{eq:hyper}, whose probability mass function is the term inside the sum in \eqref{eq:pval_sum_both2}. Since $w_j \ll N$, this distribution is well approximated by a binomial distribution, in which each 1 of column $j$ lies in one of the $F$ flagged rows with probability $\rho = F/N$,

\begin{multline}
     \Pr\bigl[\Sigma(j)=\sigma \mid \mathcal{H}_0\bigr] = \frac{\dbinom{w_j}{\sigma}\dbinom{N-w_j}{F-\sigma}}{\dbinom{N}{F}} \\
     \approx \binom{w_j}{\sigma}\rho^{\sigma}(1-\rho)^{w_j-\sigma}.
    \label{eq:h0}
\end{multline}

\noindent Under $\mathcal{H}_1$, every 1 of column $j$ lies in a flagged row, unless other columns in error cancel that row. Assuming that each row of column $j$ is canceled independently, with probability $q$,

\begin{equation}
    \Pr\bigl[\Sigma(j)=\sigma \mid \mathcal{H}_1\bigr] \approx \binom{w_j}{\sigma}(1-q)^{\sigma}q^{\,w_j-\sigma}.
    \label{eq:h1}
\end{equation}

\noindent In the likelihood ratio $\Lambda_j = \Pr[\Sigma(j) \mid \mathcal{H}_1] / \Pr[\Sigma(j) \mid \mathcal{H}_0]$, the binomial coefficients cancel, and

\begin{equation}
    \log\Lambda_j = a\,\Sigma(j) + b\,\bigl(w_j-\Sigma(j)\bigr),
    \label{eq:llr}
\end{equation}

\noindent with $a = \log\frac{1-q}{\rho}$ and $b = \log\frac{q}{1-\rho}$. Matched 1s increase $\log\Lambda_j$ and unmatched 1s decrease it. The cancellation probability $q$ increases with the number of faults $w$. Since $w$ is not known at decoding time, $q$ is estimated offline from the sampled fault patterns as a function of the syndrome weight $F$, which is available at decoding time.
 
Finally, the \emph{a priori} probability of each fault is included. Under the noise model of Section~\ref{subsec:circuit-level-experiments}, fault $j$ occurs with probability $p_j = c_j\,p$. Since $p_j \ll 1$ and $p$ is common to all faults, the posterior log-odds differs between columns only through $\log c_j$, and the score becomes

\begin{equation}
    L_j = \log\Lambda_j + \log\frac{c_j}{\bar c},
    \label{eq:Lj}
\end{equation}

\noindent where the geometric mean $\bar c$ of the coefficients centers the prior term. Faults with $c_j = 0$ never occur and are excluded. The score $L_j$ replaces $\Sigma(j)$ as the criterion to include positions in the pool of candidate positions at each iteration.

\section{GPU-Accelerated Sieving-GRAND Implementation}
\label{sec:gpu-sgrand}

\subsection{Overview}
\label{sec:overview}

\begin{figure}[ht]
    \centering
    \includegraphics[width=\columnwidth]{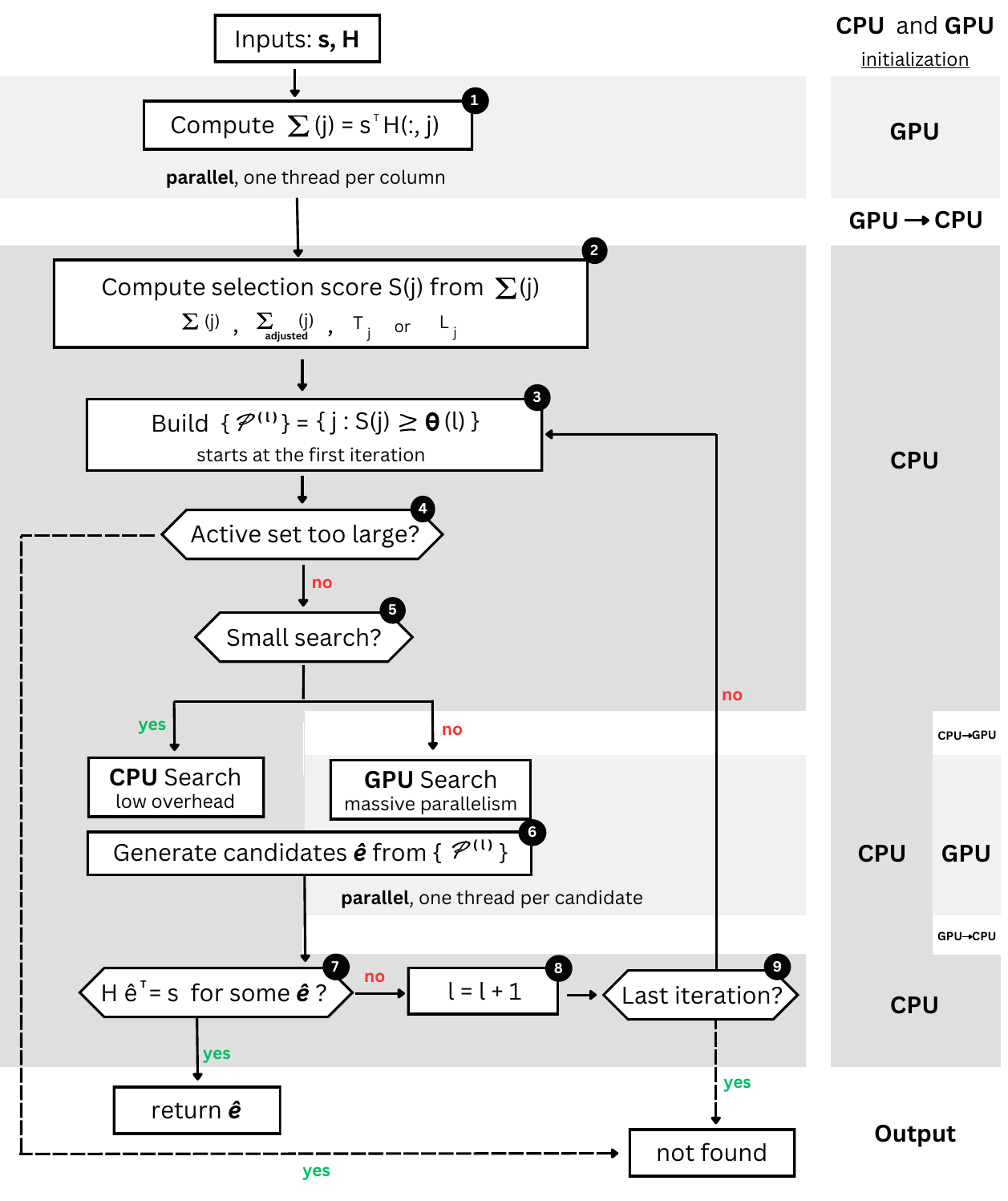}
    \caption{Overview of the GPU-accelerated Sieving-GRAND decoding pipeline. Shaded regions indicate whether each stage runs on the CPU or the GPU.}
    \label{fig:decoder_overview}
\end{figure}

The implemented decoder follows the Sieving-GRAND principle described in Section~\ref{sec:s_grand}, here adapted for the CPU/GPU pipeline shown in Fig.~\ref{fig:decoder_overview}.

\noindent At each iteration, a selection score $S(j)$ is obtained from the column score $\Sigma(j)$ of Eq.~\eqref{eq:sigma_product} and compared against a threshold $\theta(l)$.

The case with regular matrices was considered in \cite{Sieving_OJCOMS_2026}. In this case, $S(j)=\Sigma(j)$ and $\theta(l)=w_{th}$, where the threshold starts at $w_c^{\max}$, the maximum column weight of $\mathbf{H}$, and is decremented by one at each iteration down to $w_{\text{th}_{\min}}$. Columns whose score meets or exceeds $\theta(l)$ form the active position set $\mathcal{P}^{(l)}$. If $|\mathcal{P}^{(l)}|$ exceeds a fixed size limit, decoding terminates without a candidate: lowering the threshold further would only enlarge the set, making the corresponding candidate space computationally infeasible within the simulation time budget. Otherwise, candidate errors up to a maximum weight $w_{\max}$ are generated from the active set and tested against the syndrome. If no compatible candidate is found, the threshold is decremented and the process repeats until the last iteration is reached.

For the case of irregular matrices, $S(j)$ and $\theta(l)$ are given by the criteria presented in Section~\ref{sec:irregular_matrices}. The CPU/GPU dispatch strategy and the GPU kernels are detailed in Section~\ref{sec:gpu_implementation}, the decoder variants in Section~\ref{sec:decoder_variants}, and the adaptation to irregular matrices in Section~\ref{sec:irregular_matrices}.

\subsection{GPU Implementation}
\label{sec:gpu_implementation}

This section follows the CPU and GPU stages of Fig.~\ref{fig:decoder_overview} in detail. The parity-check matrix $\mathbf{H}$ is transferred to GPU memory once, before the shot simulation loop begins, and remains resident in constant memory for the entire run. Only the syndrome $\mathbf{s}$, which differs from shot to shot, is transferred to the GPU at the start of each shot. The cost of transferring $\mathbf{H}$ is therefore amortized over the run and does not add to the decoding time of each shot.

The column scoring stage is implemented using one GPU thread per column of $\mathbf{H}$. Since only nonzero syndrome rows contribute to the score, their indices are extracted once per shot, and each thread accesses only these rows. Each thread computes its column's contribution to $\Sigma(j)$ independently, with no reduction tree or inter-thread communication, and the resulting score vector is computed only once per shot since $\Sigma(j)$ does not depend on the threshold $w_{th}$. The CPU then computes $S(j)$ from the score vector and builds the active set $\mathcal{P}^{(l)}$ according to the current threshold $\theta(l)$ (steps 2 and 3 in Fig.~\ref{fig:decoder_overview}).

The candidate search is also parallelized. For an active set of size $A = |\mathcal{P}^{(l)}|$, the total number of candidate patterns tested at iteration $l$ is
\begin{equation}
    N_{\mathrm{cand}}=\sum_{w=1}^{w_{\max}}\binom{A}{w}.
\end{equation}
When dispatched to the GPU, one thread is launched per candidate, with block size chosen as a multiple of the warp size to maximize occupancy. Instead of explicitly generating and storing all combinations, each candidate is identified by an integer rank and reconstructed using combinatorial unranking. Each thread builds its estimated syndrome by XOR-ing the corresponding columns of $\mathbf{H}$ and compares it with $\mathbf{s}$. Since multiple threads may find a compatible candidate simultaneously, a synchronization mechanism ensures that only one is written to the output. A new candidate search kernel is launched at every iteration $l$. This follows from the sieving strategy itself rather than from a hardware constraint: whether the threshold is decremented and $\mathcal{P}^{(l)}$ enlarged is only decided once the current iteration's search has completed and the host has checked whether a compatible candidate was found. Searching all threshold levels within a single launch would require starting from the largest active set (at $w_{th}=w_{\text{th}_{\min}}$), which discards the computational savings that motivate sieving in the first place.

\subsection{Adaptation to Irregular Matrices}
\label{sec:irregular_matrices}

Section~\ref{sec:s_grand} shows that, for irregular parity-check matrices, the score $\Sigma(j)$ is biased toward heavy columns. Three corrections are evaluated in this work: an offset on $\Sigma(j)$, the upper-tail probability $T_j$ of \eqref{eq:pval_sum_both2}, and the likelihood ratio score $L_j$ of \eqref{eq:Lj}. All three keep the iterative structure of Sieving-GRAND, with a score $S(j)$ compared at iteration $l$ against a threshold $\theta(l)$ that decreases from one iteration to the next.

In the offset correction, each column is assigned the offset

\begin{equation}
    \mathrm{offset}(j)=w_c^{\max}-w_j,
\end{equation}

\noindent where $w_j$ is the weight of column $j$ and $w_c^{\max}$ is the maximum column weight of $\mathbf{H}$. The adjusted score becomes

\begin{equation}
    \Sigma_{\mathrm{adjusted}}(j)  = \Sigma(j)+\mathrm{offset}(j).
\end{equation}

\noindent A fully matched column therefore reaches the same maximum score $w_c^{\max}$ independently of its original weight. The thresholding procedure described in Section~\ref{sec:overview} is then applied to $\Sigma_{\mathrm{adjusted}}$, with the threshold decremented from $w_c^{\max}$ as before. This correction is a particular case of \eqref{eq:llr} with $a=0$, $b=-1$, and no prior, since $L_j = \Sigma(j) - w_j$ differs from $\Sigma_\text{adjusted}(j)$ only by the constant $w_c^{\max}$. It ranks the columns only by their unmatched 1s.

With the likelihood ratio score, the columns are sorted by decreasing $L_j$, and the threshold at iteration $l$ is

\begin{equation}
    \lambda(l) = a\,(w_c^{\max} - l + 1) + b\,(l-1), \qquad l = 1, \dots, 2w_c^{\max}+1,
    \label{eq:llr_levels}
\end{equation}

\noindent which is the log-likelihood ratio of a column of maximum weight with $l-1$ unmatched 1s. Since $a$ and $b$ depend only on $F$, they are precomputed for every $F$.

With the upper-tail probability, the columns are sorted by increasing $T_j$, and the threshold at iteration $l$ is the upper-tail probability of the same reference column,
\begin{equation}
    \alpha(l) = \Pr\bigl[y \geq w_c^{\max} - l + 1\bigr], \qquad l = 1, \dots, w_c^{\max}+1,
\label{eq:alpha_levels}
\end{equation}

\noindent where $y \sim \mathrm{Hypergeometric}(N, w_c^{\max}, F)$. Position $j$ is included when $T_j \leq \alpha(l)$. The values of $T_j$ are precomputed for every $F$, $w_j$, and $\Sigma(j)$, and no prior is included.

For both $L_j$ and $T_j$, iterations that add no new columns are skipped. Unlike in the offset correction, when $|\mathcal{P}^{(l)}|$ reaches 100, the search is restricted to the 99 best-ranked columns and stops after that iteration.

\subsection{Decoder Variants}
\label{sec:decoder_variants}

Under code-capacity noise, three execution strategies are considered. The \textit{\textbf{CPU}} decoder evaluates candidates sequentially and avoids GPU overhead for small searches. The \textit{\textbf{GPU}} decoder evaluates candidates in parallel and is more suitable as the candidate space increases. The \textit{\textbf{Hybrid}} decoder selects between both implementations according to the active set size, using the CPU below a fixed threshold and the GPU otherwise. Two additional variants, \textit{\textbf{Hybrid Prob}} and \textit{\textbf{Hybrid with List}}, build on the \textit{Hybrid} decoder by modifying the order in which candidate weights are searched. \textit{Hybrid Prob} uses statistics from previous \textit{Hybrid} decoder executions (detailed in Appendix~\ref{app:phase-ordering}) to determine which group of candidate weights is more likely to contain a solution for a given active set size and searches that group first. \textit{Hybrid with List} addresses the fact that, since GPU threads execute in parallel and complete in a nondeterministic order, the first compatible candidate found is not guaranteed to have the lowest weight. Several compatible candidates are therefore retained during the same search, after which the candidate with the highest probability is selected.

Under code-capacity noise, all variants use the original score $\Sigma(j)$. Under circuit-level noise, \textit{Hybrid} and \textit{Hybrid Prob} are combined with the selection criteria of Section~\ref{sec:irregular_matrices}, giving the four decoders \textit{\textbf{Hybrid Offset}}, \textit{\textbf{Hybrid Prob Offset}}, \textit{\textbf{Hybrid Hypergeometric}}, and \textit{\textbf{Hybrid LLR}}. In \textit{Hybrid Prob Offset}, the phase ordering uses statistics from previous \textit{Hybrid Offset} executions. All decoders are summarized in Table~\ref{tab:decoders}.
 
\begin{table}[!ht]
\centering
\caption{Summary of the Sieving-GRAND decoders. CC: code-capacity; CLN: circuit-level noise; $\Sigma_\text{adj}=\Sigma_\text{adjusted}$. For \textit{Hybrid Hypergeometric}, positions are included when $T_j\leq\alpha(l)$.}
\label{tab:decoders}
\footnotesize
\resizebox{\columnwidth}{!}{%
\begin{tabular}{@{}lllll@{}}
\toprule
Decoder & Noise & $S(j)$ & $\theta(l)$ & Search \\
\midrule
CPU & CC & $\Sigma(j)$ & $w_{th}$ & CPU \\
GPU & CC & $\Sigma(j)$ & $w_{th}$ & GPU \\
Hybrid & CC & $\Sigma(j)$ & $w_{th}$ & CPU/GPU \\
Hybrid Prob & CC & $\Sigma(j)$ & $w_{th}$ & CPU/GPU, phase ord. \\
Hybrid with List & CC & $\Sigma(j)$ & $w_{th}$ & CPU/GPU, most prob. \\
Hybrid Offset & CLN & $\Sigma_\text{adj}(j)$ & $w_{th}$ & CPU/GPU \\
Hybrid Prob Offset & CLN & $\Sigma_\text{adj}(j)$ & $w_{th}$ & CPU/GPU, phase ord. \\
Hybrid Hypergeometric & CLN & $T_j$ & $\alpha(l)$, \eqref{eq:alpha_levels} & CPU/GPU \\
Hybrid LLR & CLN & $L_j$ & $\lambda(l)$, \eqref{eq:llr_levels} & CPU/GPU \\
\bottomrule
\end{tabular}}
\end{table}

\section{Experimental Methodology}
\label{sec:experimental-methodology}

\subsection{Hardware and Software Setup}
The proposed decoders were implemented in C/CUDA and evaluated using the computational resources summarized in Table~\ref{tab:hardware-setup}. Python was used for data generation and post-processing. Circuit-level noise was simulated with Stim~\cite{gidney2021stim}, while the BP-family reference decoders were evaluated using the \texttt{qldpc}~\cite{perlin2023qldpc} and \texttt{relay-bp}~\cite{mullerImprovedBeliefPropagation2025} packages, and Tesseract using the \texttt{tesseract-decoder} package of~\cite{aghababaiebeni2025tesseract}.

\begin{table}[ht]
    \centering
    \caption{Computational resources used for the experiments.}
    \label{tab:hardware-setup}
    \begin{tabular}{ll}
        \hline
        \textbf{Resource} & \textbf{Configuration} \\
        \hline
        CPU allocation & 16 vCPUs \\
        GPU allocation & 1 GPU, 96 GB VRAM \\
        RAM allocation & 64 GB \\
        GPU & NVIDIA RTX PRO 6000 Blackwell Max-Q \\
        \hline
    \end{tabular}
\end{table}

\subsection{Logical Errors: Accounting for Degeneracy}
\label{subsec:logical-failure-criterion}

For a candidate error pattern $\hat{\mathbf{e}}$ to be accepted, it is sufficient that its syndrome match the measured one. However, this does not guarantee that $\hat{\mathbf{e}}$ restores the encoded logical state, since CSS codes are degenerate: multiple corrections can share the same syndrome while differing in their logical effect \cite{gottesman_stabilizer_thesis_1997,Bravyi_2024}. In the code-capacity setting, let $\boldsymbol{\delta} = \mathbf{e} \oplus \hat{\mathbf{e}}$ denote the residual error between the true error $\mathbf{e}$ and the decoder's estimate $\hat{\mathbf{e}}$. Considering, without loss of generality, the $Z$-type component of the residual (the $X$-type case follows by symmetry, exchanging $\mathbf{H}_X$ and $\mathbf{H}_Z$), $\boldsymbol{\delta}$ does not introduce a logical failure if it lies in the row space of $\mathbf{H}_Z$,

\begin{equation}
    \boldsymbol{\delta} \in \mathrm{rowspace}(\mathbf{H}_Z),
    \label{eq:logical-failure-rowspace}
\end{equation}

\noindent in which case $\boldsymbol{\delta}$ acts as a stabilizer and the correction is logically equivalent to the true error. Since $\hat{\mathbf{e}}$ is only accepted when it reproduces the measured syndrome, $\boldsymbol{\delta}$ is guaranteed to satisfy $\boldsymbol{\delta}\in\ker(\mathbf{H}_X)$. A logical failure occurs precisely when, in addition, $\boldsymbol{\delta}$ fails to be a stabilizer,

\begin{equation}
    \boldsymbol{\delta} \in \ker(\mathbf{H}_X)\setminus\mathrm{rowspace}(\mathbf{H}_Z),
    \label{eq:logical-failure-kernel}
\end{equation}

\noindent meaning that $\hat{\mathbf{e}}$ and $\mathbf{e}$ differ by a non-trivial logical operator \cite{gottesman_stabilizer_thesis_1997,Bravyi_2024}. In the circuit-level setting, this criterion is applied directly using $\mathbf{L}^{\mathrm{dem}}$, the binary matrix relating fault events to logical observables, rather than through the row space and kernel of the CSS matrices. Given an estimated fault-event vector $\hat{\mathbf{f}}$, the estimated logical observable is

\begin{equation}
    \mathbf{l}_{\mathrm{estimated}} = \mathbf{L}^{\mathrm{dem}}\hat{\mathbf{f}}^{T},
\end{equation}

\noindent and the decoding attempt is classified as a logical failure whenever $\mathbf{l}_{\mathrm{estimated}} \neq \mathbf{l}_{\mathrm{real}}$, where $\mathbf{l}_{\mathrm{real}}$ is the logical observable produced by the simulated shot. Both formulations express the same underlying criterion: a correction is accepted if and only if it reproduces the measured syndrome and matches the true logical outcome, not merely the true physical error.

\subsection{Code-Capacity Experiments}
\label{subsec:code-capacity-experiments}

The considered qLDPC codes, taken from~\cite{Bravyi_2024}, are summarized in Table~\ref{tab:matrices}. Each code is described by the parameters $[n,k,d]$, where $n$ is the number of physical data qubits, $k$ is the number of encoded logical qubits, and $d$ is the minimum code distance. The number of parity checks corresponds to the number of rows of the considered parity-check matrix. All matrices are regular, with column weight $w_c=3$ and row weight $w_r=6$.

\begin{table}[!ht]
    \centering
    \caption{qLDPC matrices used in the code-capacity experiments, taken from~\cite{Bravyi_2024}.}
    \label{tab:matrices}
    \begin{tabular}{lccc}
        \hline
        Matrix & $[n,k,d]$ & Rows & Col./row weight \\
        \hline
        hx\_ibm\_72  & $[72,12,6]$   & 36  & 3/6 \\
        hx\_ibm\_108 & $[108,8,10]$  & 54  & 3/6 \\
        hx\_ibm\_144 & $[144,12,12]$ & 72  & 3/6 \\
        hx\_ibm\_288 & $[288,12,18]$ & 144 & 3/6 \\
        hx\_ibm\_784 & $[784,24,24]$ & 392 & 3/6 \\
        \hline
    \end{tabular}
\end{table}

For an effective bit-flip probability $p^{\mathrm{eff}}_{\mathrm{x}} = 2p/3$, which accounts for the pure $X$ errors and the $X$ component of the $Y$ errors, each occurring with probability $p/3$ under the depolarizing model, the probability of observing an error of weight $w$ is

\begin{equation}
    P(W=w\mid p^{\mathrm{eff}}_{\mathrm{x}}) = \binom{n}{w}\left(p^{\mathrm{eff}}_{\mathrm{x}}\right)^{w}\left(1-p^{\mathrm{eff}}_{\mathrm{x}}\right)^{n-w}.
    \label{eq:cc-weight-probability}
\end{equation}

\noindent Using an importance sampling approach~\cite{jeruchim_1984}, samples are drawn at fixed weights rather than at the effective bit-flip probability $p^{\mathrm{eff}}_{\mathrm{x}}$ itself, and a quantity of interest, $g$, is reconstructed from these fixed-weight measurements as

\begin{equation}
    g(p^{\mathrm{eff}}_{\mathrm{x}}) = \sum_{w=0}^{w_{\mathrm{trunc}}} P(W=w\mid p^{\mathrm{eff}}_{\mathrm{x}})\,g(w),
    \label{eq:ler-reconstruction}
\end{equation}

\noindent where $g(w)$ denotes either the logical error rate $\mathrm{LER}(w)$ or the mean decoding time $\tau(w)$ measured at fixed weight $w$. The truncation weight $w_{\mathrm{trunc}}$ is chosen independently for each quantity such that the neglected tail probability

\begin{equation}
    \sum_{w=w_{\mathrm{trunc}}+1}^{n}
    \binom{n}{w}\left(p^{\mathrm{eff}}_{\mathrm{x}}\right)^{w}\left(1-p^{\mathrm{eff}}_{\mathrm{x}}\right)^{n-w}
    \leq 10^{-6}
    \label{eq:cc-truncation}
\end{equation}

\noindent remains insignificant compared to the logical error rates of interest in this work. Error patterns are generated at fixed weights, with the largest number of samples concentrated on weights from 1 to $w_{\max}=6$, which is the maximum candidate weight searched by the decoder. For the logical error rate, $w_{\mathrm{trunc}}$ is set to the largest error weight characterized for each matrix: $w_{\mathrm{trunc}}=7$ for \texttt{hx\_ibm\_72} and $w_{\mathrm{trunc}}=9$ for the remaining matrices, evaluated with far fewer samples than the lower weights. At these higher weights, $\mathrm{LER}(w)$ is close to one: for larger and sparser matrices, degenerate error patterns become increasingly rare within the GRAND search budget, so only a small number of samples is needed to characterize this near-unity behavior. For the mean decoding time, $w_{\mathrm{trunc}}=w_{\max}$. Beyond $w_{\max}$, compatible candidates are found too infrequently for the measured decoding times to provide a representative characterization. Including these samples would therefore bias the reconstruction toward the few shots that happen to yield a successful decoding. Restricting $\tau(p^{\mathrm{eff}}_{\mathrm{x}})$ to $w\leq w_{\max}$ provides a consistent characterization of GRAND's decoding-time behavior for comparison with the reference decoders, which are not subject to this restriction. The number of shots generated at each weight and the resulting truncation tolerances for each matrix are reported in Appendix~\ref{app:sampling-cc}.

\subsection{Circuit-Level Experiments}
\label{subsec:circuit-level-experiments}

Circuit-level experiments are performed for \texttt{hx\_ibm\_72}. Following Section~\ref{sec:noise_models}, $d+1=7$ rounds are simulated with Stim~\cite{gidney2021stim}, i.e., $d=6$ rounds of syndrome extraction followed by the final data-qubit measurement, under the circuit-level noise model described in Section~\ref{sec:noise_models}. The resulting detector error model is converted into two binary matrices: $\mathbf{H}^{\mathrm{dem}}$, relating fault events to detector syndromes, and $\mathbf{L}^{\mathrm{dem}}$, relating fault events to logical observables. For the circuit and noise model considered, these matrices do not depend on $p$: only the fault-event probabilities $p_j$ change with $p$. This property allows the fixed-weight error sets constructed below to be generated once and reused across all simulated values of $p$. The resulting DEM configuration is summarized in Table~\ref{tab:dem-matrices}.

\begin{table}[!ht]
    \centering
    \caption{DEM configuration used in the circuit-level experiments.}
    \label{tab:dem-matrices}
    \begin{tabular}{ccccc}
        \hline
        \textbf{Code} & \textbf{Matrix} & \textbf{Rounds ($d+1$)} & $\mathbf{H}^{dem}$ & $\mathbf{L}^{dem}$ \\
        \hline
        $[72,12,6]$ & \textit{hx\_ibm\_72} & 7 & $252\times2664$ & $12\times2664$ \\
        \hline
    \end{tabular}
\end{table}

Let $\mathcal{S}$ denote a subset of fault events with $|\mathcal{S}|=w$. Since each fault event occurs independently with probability $p_j$, the total error weight $W$ follows a Poisson binomial distribution~\cite{fernandez2010closedform}:

\begin{equation}
    P(W=w)=\sum_{\mathcal{S}:|\mathcal{S}|=w}\prod_{j\in \mathcal{S}}p_j\prod_{j\notin \mathcal{S}}(1-p_j).
    \label{eq:poisson-binomial}
\end{equation}

\noindent By generating detector error models at different values of $p$, the fault-event probabilities are found to scale linearly, $p_j=c_jp$, where $c_j$ is a coefficient specific to fault event $j$. For the small error probabilities considered, $(1-p_j)\approx 1$, so

\begin{subequations}
\begin{align}
    P(W=w\mid p) &\approx p^w e_w(c), \label{eq:cln-weight-prob}\\
    e_w(c) &= \sum_{\mathcal{S}:|\mathcal{S}|=w}\prod_{j\in \mathcal{S}}c_j, \label{eq:ew-elementary-symmetric}
\end{align}
\end{subequations}

\noindent is computed once as a preprocessing step by grouping fault events by coefficient, since only a small number of distinct coefficients occur. This approximation allows fixed-weight patterns to be generated once and reused across all considered values of $p$, as detailed in Appendix~\ref{app:cln-derivation}. Unlike the code-capacity matrices, $\mathbf{H}^{\mathrm{dem}}$ is irregular, and fault events with larger $c_j$ contribute disproportionately to $P(W=w \mid p)$. Sampling fixed-weight patterns uniformly would therefore not reflect their true relative likelihood. From Eq.~\eqref{eq:cln-weight-prob}, the probability of a specific combination $\mathcal{S}$ given $W=w$ is

\begin{equation}
    P(\mathcal{S}\mid W=w)\approx\frac{p^w\prod_{j\in \mathcal{S}}c_j}{p^we_w(c)}=\frac{\prod_{j\in \mathcal{S}}c_j}{e_w(c)},
    \label{eq:cln-conditional-pattern}
\end{equation}

\noindent which is independent of $p$, since $p^w$ cancels. Fixed-weight patterns are therefore generated once, by grouping fault events by coefficient and sampling groups with larger $c_j$ more frequently, and reused for all considered values of $p$. The corresponding detector syndrome and logical outcome for each pattern are obtained by XOR-ing the selected columns of $\mathbf{H}^{\mathrm{dem}}$ and $\mathbf{L}^{\mathrm{dem}}$, respectively. The selection criteria described in Section~\ref{sec:irregular_matrices} are used to account for this irregularity during decoding. Each fixed-weight pattern is decoded only once. To evaluate performance at a specific $p$, $P(W=w\mid p)$ is computed from Eq.~\eqref{eq:cln-weight-prob}, and the logical error rate and mean decoding time are reconstructed following the same importance sampling principle~\cite{jeruchim_1984} as in Eq.~\eqref{eq:ler-reconstruction}. As in the code-capacity experiments, $w_{\mathrm{trunc}}$ is chosen independently for each quantity: $w_{\mathrm{trunc}}=11$ for the logical error rate, such that the neglected tail probability remains below $\varepsilon=10^{-6}$, and $w_{\mathrm{trunc}}=w_{\max}$ for the mean decoding time, for the same reason discussed in Section~\ref{subsec:code-capacity-experiments}. The number of shots generated at each weight and the resulting truncation tolerances are reported in Appendix~\ref{app:sampling-cln}.

\subsection{Decoder Configuration and Metrics}
\label{subsec:decoder-configuration}

All Sieving-GRAND implementations search candidate corrections up to weight $w_{\max}=6$. The active set size limit introduced in Section~\ref{sec:overview} is set to 300 for code-capacity experiments. Under circuit-level noise, a lower limit of 100 is used, which follows from the lower selectivity of the sieving stage on $\mathbf{H}^{\mathrm{dem}}$. The active set easily exceeds 100 positions, and with 100 positions, a search up to $w_{\max}$ already involves about $1.3\times10^{9}$ candidates. In the Hybrid decoder, searches with at most 10 active positions are executed on the CPU, while larger searches are assigned to the GPU. These parameters are summarized in Table~\ref{tab:search-limits-thresholds}.

\begin{table}[!ht]
    \centering
    \caption{Search limits and implementation thresholds. CC: code-capacity; CLN: circuit-level noise.}
    \label{tab:search-limits-thresholds}
    \begin{tabular}{ll}
        \hline
        \textbf{Parameter} & \textbf{Value} \\
        \hline
        $w_{\max}$ & 6 \\
        $w_{\text{th}_{\min}}$ & 1 \\
        $|\mathcal{P}^{(l)}|_{\max}$, CC & 300 \\
        $|\mathcal{P}^{(l)}|_{\max}$, CLN & 100 \\
        CPU search & $|\mathcal{P}^{(l)}| \leq 10$ \\
        GPU search & $|\mathcal{P}^{(l)}| > 10$ \\
        \hline
    \end{tabular}
\end{table}

\noindent Standard BP, BP+OSD, and Relay-BP are used as reference decoders, together with Tesseract. BP uses the min-sum rule with a parallel update schedule and a maximum number of iterations equal to the number of error mechanisms. BP+OSD uses the same BP configuration followed by OSD-CS of order 7~\cite{panteleevDegenerateQuantumLDPC2021}. Relay-BP uses parameter $\gamma_0=0.65$, 80 initial BP iterations, up to 100 relay legs with 60 iterations per leg, and stops after collecting five candidates~\cite{mullerImprovedBeliefPropagation2025}.

The main performance metrics are logical error rate and decoding time. A decoding attempt is considered a logical failure when no compatible candidate is found or when the logical failure criterion of Section~\ref{subsec:logical-failure-criterion} is met.

\section{Performance on the Code-Capacity Noise Model}

\subsection{Decoder Implementation Comparison}
\label{subsec:decoder-implementation-comparison}
\begin{figure}[!h]
    \centering
    \fgplot{Decoding time vs.\ $|\mathcal{P}^{(l)}|_{\max}$}{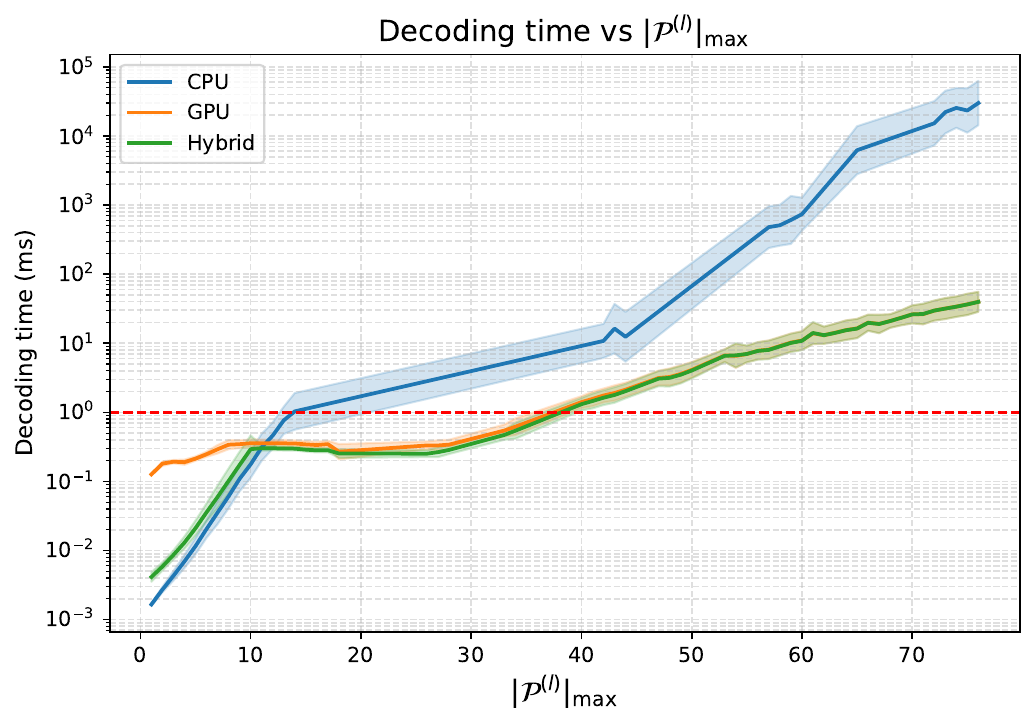}{$|\mathcal{P}^{(l)}|_{\max}$}{1\columnwidth}{19 28 0 24}{5.3}{Decoding time (ms)}{8}    \caption{Mean decoding time as a function of $|\mathcal{P}^{(l)}|_{\max}$ for the \textit{CPU}, \textit{GPU}, and \textit{Hybrid} implementations for \texttt{hx\_ibm\_784}.}
    \label{fig:cpu-gpu-hybrid-time}
\end{figure}

This section presents decoding time results for the \textit{CPU}, \textit{GPU}, and \textit{Hybrid} strategies and for the two additional variants introduced in Section~\ref{sec:decoder_variants}: probabilistic phase ordering (\textit{Hybrid Prob}) and near-ML (\textit{Hybrid with List}). Figure~\ref{fig:cpu-gpu-hybrid-time} shows the mean decoding time as a function of $|\mathcal{P}^{(l)}|_{\max}$ for \texttt{hx\_ibm\_784}. A horizontal line at $1\,\mathrm{ms}$ is included as a visual reference and does not represent a universal latency requirement for QEC. The \textit{CPU} is competitive for small active sets but scales poorly as $|\mathcal{P}^{(l)}|_{\max}$ grows, while the \textit{GPU} is dominated by launch overhead at a small scale but becomes favorable as increasing parallelism reduces its relative impact. Neither implementation is therefore optimal across the full range: the \textit{Hybrid} decoder combines both regimes by dispatching between \textit{CPU} and \textit{GPU} based on this crossover, using the active set size threshold of 10 described in Table~\ref{tab:search-limits-thresholds}.

\noindent Among the \textit{Hybrid}-based variants, \textit{Hybrid Prob} is expected to achieve the lowest decoding time, since its early exit mechanism prioritizes the most likely weight group rather than testing groups in a fixed order. Table~\ref{tab:cpu-gpu-hybrid} reports the decoding time for each strategy relative to \textit{Hybrid Prob}, by error weight, for \texttt{hx\_ibm\_784}: a value of $\times n$ indicates that the corresponding strategy is $n$ times slower than \textit{Hybrid Prob} at that weight.

\begin{table}[!ht]
    \centering
    \caption{Decoding time relative to \textit{Hybrid Prob}, by error weight, for \texttt{hx\_ibm\_784}.}
    \label{tab:cpu-gpu-hybrid}
    \begin{tabular}{c|cccc}
        \hline
        $w$ & \textit{CPU} & \textit{GPU} & \textit{Hybrid} & \textit{Hybrid with List} \\
        \hline
        1 & $\times0.8$ & $\times37.1$ & $\times0.8$ & $\times1.0$ \\
        2 & $\times0.9$ & $\times42.3$ & $\times0.9$ & $\times1.1$ \\
        3 & $\times1.5$ & $\times4.9$ & $\times1.1$ & $\times1.1$ \\
        4 & $\times24.3$ & $\times1.7$ & $\times1.2$ & $\times1.3$ \\
        5 & $\times205.9$ & $\times1.1$ & $\times1.4$ & $\times1.5$ \\
        6 & $\times1490.9$ & $\times1.0$ & $\times1.5$ & $\times1.5$ \\
        \hline
    \end{tabular}
\end{table}

\noindent The results largely confirm this expectation: \textit{Hybrid Prob} is the fastest variant for $w\geq3$, reaching three orders of magnitude over the \textit{CPU} decoder at $w=6$, though \textit{CPU} and standard \textit{Hybrid} are marginally faster at $w=1$ and $w=2$, where the search space per weight group is already too small for early exit to help. This advantage becomes substantially more pronounced under circuit-level noise (Section~\ref{sec:cln-results}). \textit{Hybrid with List} is consistently the slowest of the Hybrid-based variants, due to its additional post-processing step, while both \textit{Hybrid} and \textit{Hybrid Prob} outperform the individual \textit{CPU} and \textit{GPU} implementations, confirming that dispatching by active set size captures the advantage of each.

\subsection{Decoding Time and Matrix Size}
\label{subsec:decoding-time-matrix-size}

\begin{figure}[!ht]
    \centering
    \begin{subfigure}[b]{0.48\textwidth}
        \centering
        \fgplot{(a) Mean decoding time vs.\ error weight}{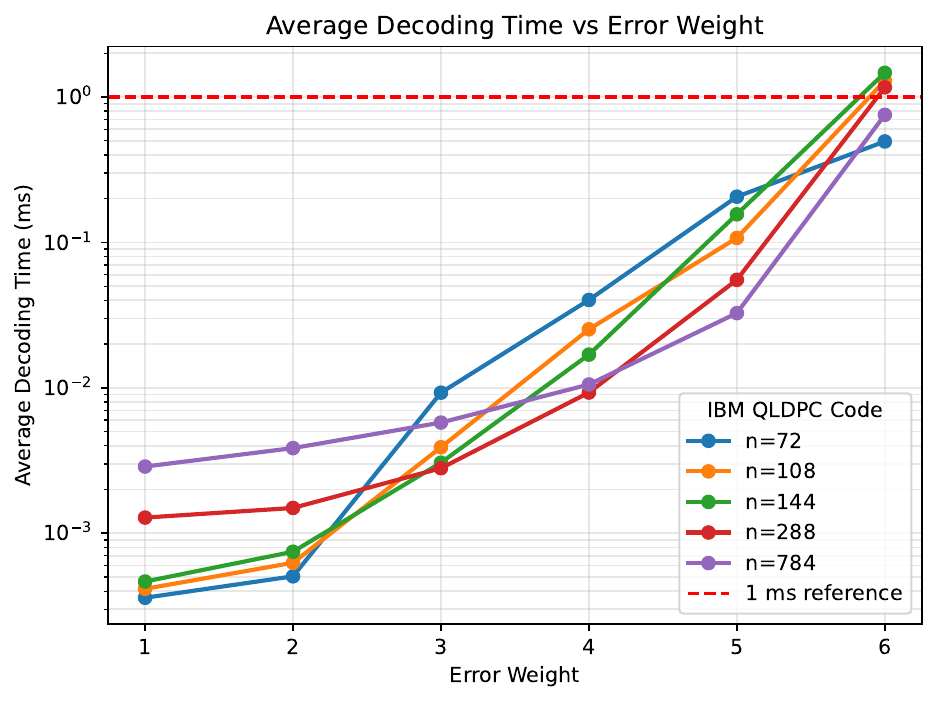}{Error weight}{\textwidth}{19 20 0 20}{6.5}{Mean decoding time (ms)}{8}
    \end{subfigure}
    \\[0.7em]
    \begin{subfigure}[b]{0.48\textwidth}
        \centering
        \fgplot{(b) Fraction of attempts completed}{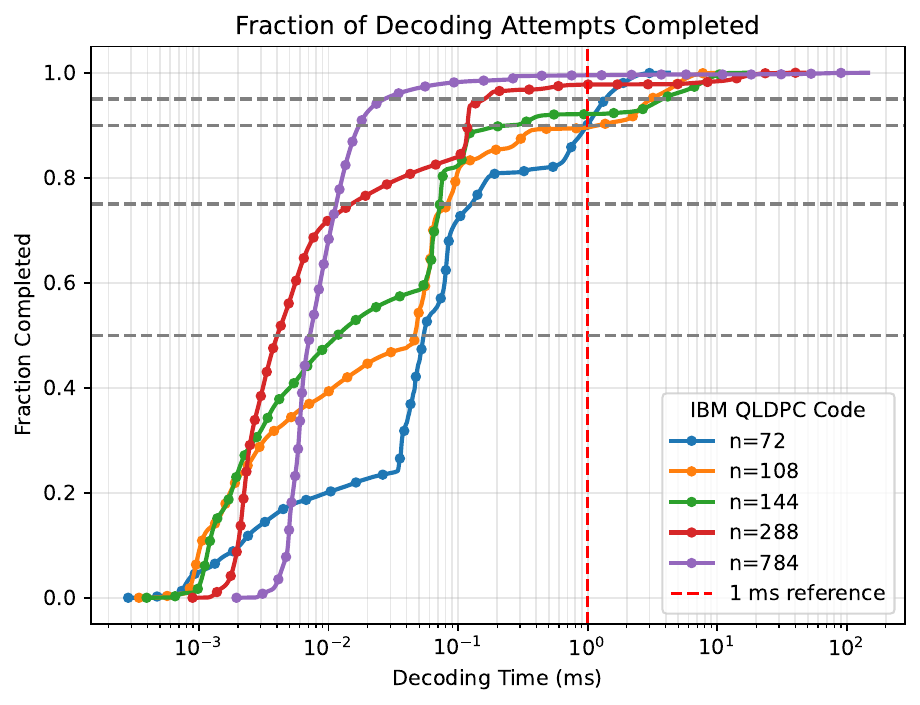}{Decoding time (ms)}{\textwidth}{19 21 0 20}{6.5}{Fraction completed}{8}
    \end{subfigure}
    \caption{(a) Mean decoding time as a function of error weight, and (b) empirical cumulative distribution function of decoding time, for the \textit{Hybrid Prob} implementation across all five qLDPC matrices considered.}
    \label{fig:time-and-ecdf}
\end{figure}

Figure~\ref{fig:time-and-ecdf} shows the mean decoding time as a function of error weight and the empirical cumulative distribution function of the decoding time for the \textit{Hybrid Prob} implementation across all five matrices considered. Larger matrices are not necessarily slower. In Fig.~\ref{fig:time-and-ecdf}(a), smaller matrices are faster at low error weights, where the decoding time is dominated by the syndrome and column score computation, but larger matrices become faster than several smaller ones as the error weight increases. Fig.~\ref{fig:time-and-ecdf}(b) shows the aggregate effect: \texttt{hx\_ibm\_784}, despite having more than ten times as many physical qubits as \texttt{hx\_ibm\_72}, reaches high completion fractions at substantially shorter decoding times. Table~\ref{tab:p90-by-matrix} makes this trend explicit through the $P_{50}$, $P_{75}$, and $P_{90}$ decoding times, the times below which 50\%, 75\%, and 90\% of decoding attempts are completed for each matrix. The $P_{75}$ percentile decreases monotonically from \texttt{hx\_ibm\_72} to \texttt{hx\_ibm\_784}, while the $P_{90}$ percentile follows a similar overall trend, despite a slight increase from \texttt{hx\_ibm\_72} to \texttt{hx\_ibm\_108}. The $P_{50}$ trend is similar overall, though \texttt{hx\_ibm\_288} achieves a slightly lower median decoding time than \texttt{hx\_ibm\_784}, indicating that this behavior is most pronounced in the tail of the distribution rather than in the typical case. Although all matrices share the same row and column weights, larger matrices are sparser relative to their size, giving individual columns more distinctive syndrome contributions. This allows the sieving stage to produce a smaller and more informative active set after the first iteration, restricting the effective candidate space more efficiently. Effective search complexity is therefore governed more by the size of the active set produced by sieving than by the number of physical qubits alone.

\begin{table}[!ht]
    \centering
    \caption{$P_{50}$, $P_{75}$, and $P_{90}$ decoding time for the \textit{Hybrid Prob} implementation, by matrix.}
    \label{tab:p90-by-matrix}
    \begin{tabular}{lccc}
        \hline
        \textbf{Matrix} & \textbf{$P_{50}$ (ms)} & \textbf{$P_{75}$ (ms)} & \textbf{$P_{90}$ (ms)} \\
        \hline
        \texttt{hx\_ibm\_72}  & 0.0542 & 0.1266 & 0.9918 \\
        \texttt{hx\_ibm\_108} & 0.0465 & 0.0827 & 1.2163 \\
        \texttt{hx\_ibm\_144} & 0.0118 & 0.0722 & 0.2625 \\
        \texttt{hx\_ibm\_288} & 0.0040 & 0.0150 & 0.1181 \\
        \texttt{hx\_ibm\_784} & 0.0072 & 0.0114 & 0.0172 \\
        \hline
    \end{tabular}
\end{table}

\subsection{Sieving Approximation Limitations}
\label{subsec:sieving-limitations}

A complete search up to $w_{\max}=6$ would test every possible error pattern within this weight range. However, this guarantee is lost after the sieving step, due to the column ghosting phenomenon described in Section~\ref{sec:s_grand}: a column in the support of the true error is excluded from $\mathcal{P}^{(l)}$ at every iteration whenever its final score is zero, in which case the corresponding correction can no longer be generated regardless of its weight. Table~\ref{tab:not-found-fixed-weight} reports the number of fixed-weight patterns, with $w\leq w_{\max}=6$, for which no candidate was returned for this reason.

\begin{table}[!ht]
    \small
    \centering
    \caption{Decoding attempts that return no candidate for fixed-weight error patterns with $w\leq w_{\max}=6$.}
    \label{tab:not-found-fixed-weight}
    \begin{tabular}{lccc}
        \hline
        \textbf{Matrix} & \textbf{Tested patterns} & \textbf{Not found} & \textbf{Rate (\%)} \\
        \hline
        hx\_ibm\_72  & 500000  & 3 & $6.0\times10^{-4}\,\%$ \\
        hx\_ibm\_108 & 700000  & 3 & $4.3\times10^{-4}\,\%$ \\
        hx\_ibm\_144 & 1000000 & 4 & $4.0\times10^{-4}\,\%$ \\
        hx\_ibm\_288 & 1500000 & 5 & $3.3\times10^{-4}\,\%$ \\
        hx\_ibm\_784 & 2000000 & 6 & $3.0\times10^{-4}\,\%$ \\
        \hline
    \end{tabular}
\end{table}

\noindent These events occur at a rate of at most $6.0\times10^{-4}\,\%$ across the tested matrices. For the IBM codes, with $w_c=3$, Theorem~\ref{thm:ghosting} requires $w\ge4$ for ghosting to occur. In the implementation, such an event is recorded as \textit{not found} and is counted as a decoding failure in the logical error rate, even though it does not satisfy the logical failure criterion of Section~\ref{subsec:logical-failure-criterion}, which applies only once a candidate has been returned.

\subsection{Logical Error Rate}
\label{subsec:reconstructed-ler}

\begin{figure*}[!t]
    \centering
    \begin{subfigure}[t]{0.329\textwidth}
        \centering
        \fgplot{(a) Logical error rate, \texttt{hx\_ibm\_72}}{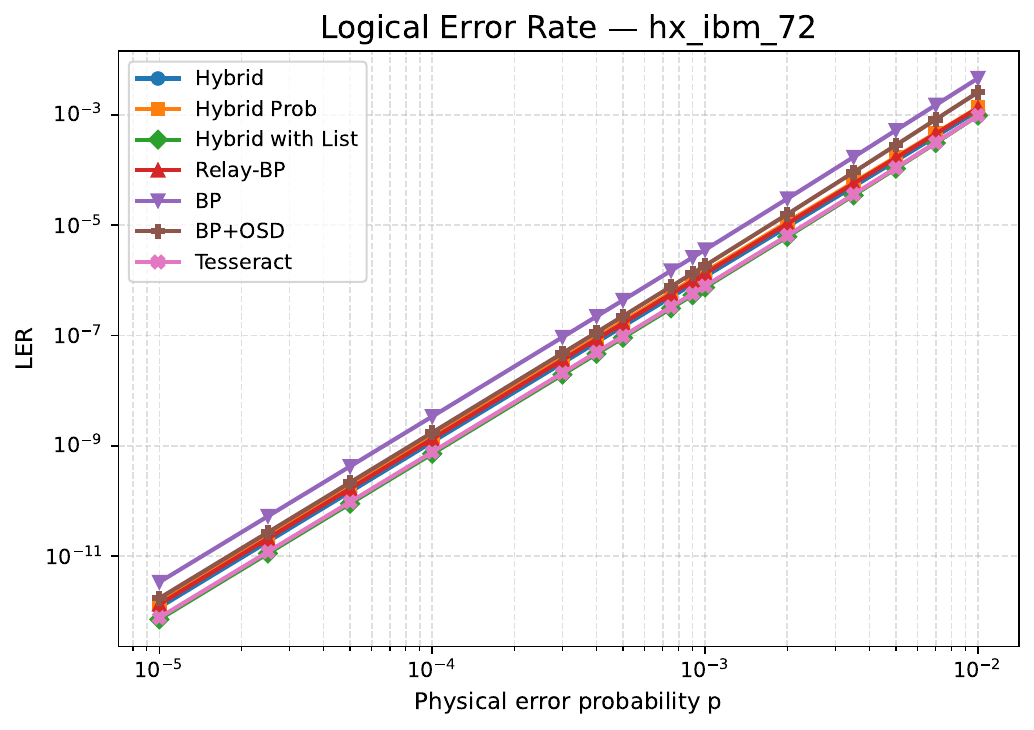}{Bit-flip probability $p^{\mathrm{eff}}_{\mathrm{x}}=\tfrac{2}{3}\,p$}{\textwidth}{19 22 0 23}{4}{LER}{6}
    \end{subfigure}
    \hfill
    \begin{subfigure}[t]{0.329\textwidth}
        \centering
        \fgplot{(b) Logical error rate, \texttt{hx\_ibm\_72} (zoom)}{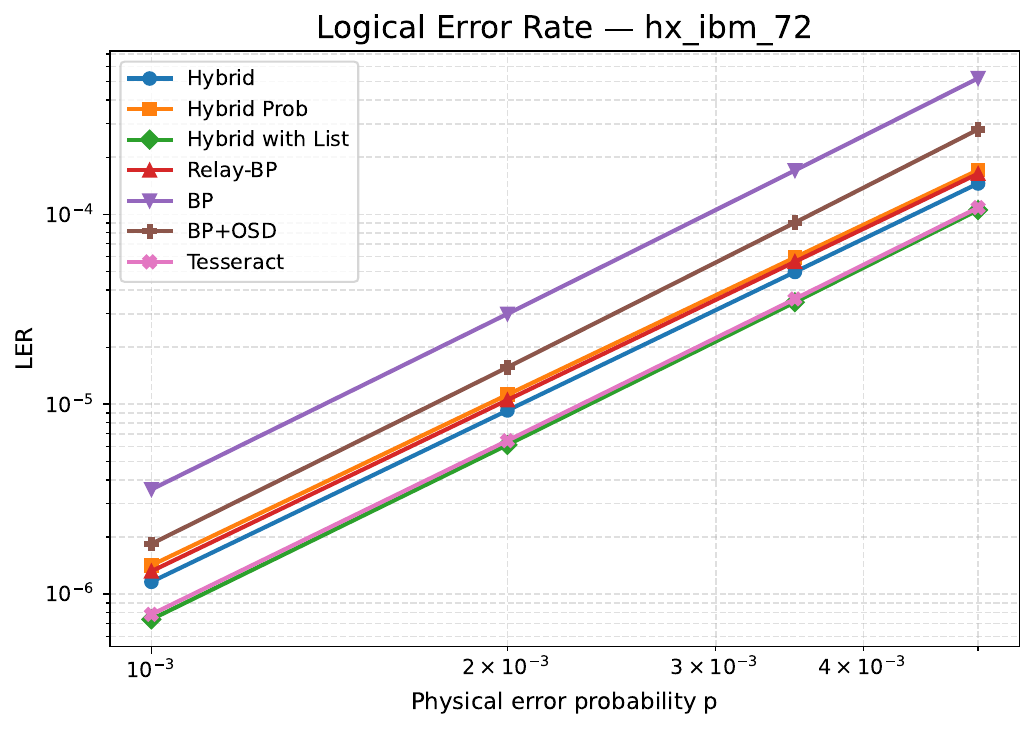}{Bit-flip probability $p^{\mathrm{eff}}_{\mathrm{x}}=\tfrac{2}{3}\,p$}{\textwidth}{19 22 0 23}{4}{LER}{6}
    \end{subfigure}
    \hfill
    \begin{subfigure}[t]{0.329\textwidth}
        \centering
        \fgplot{(c) Logical error rate, \texttt{hx\_ibm\_108}}{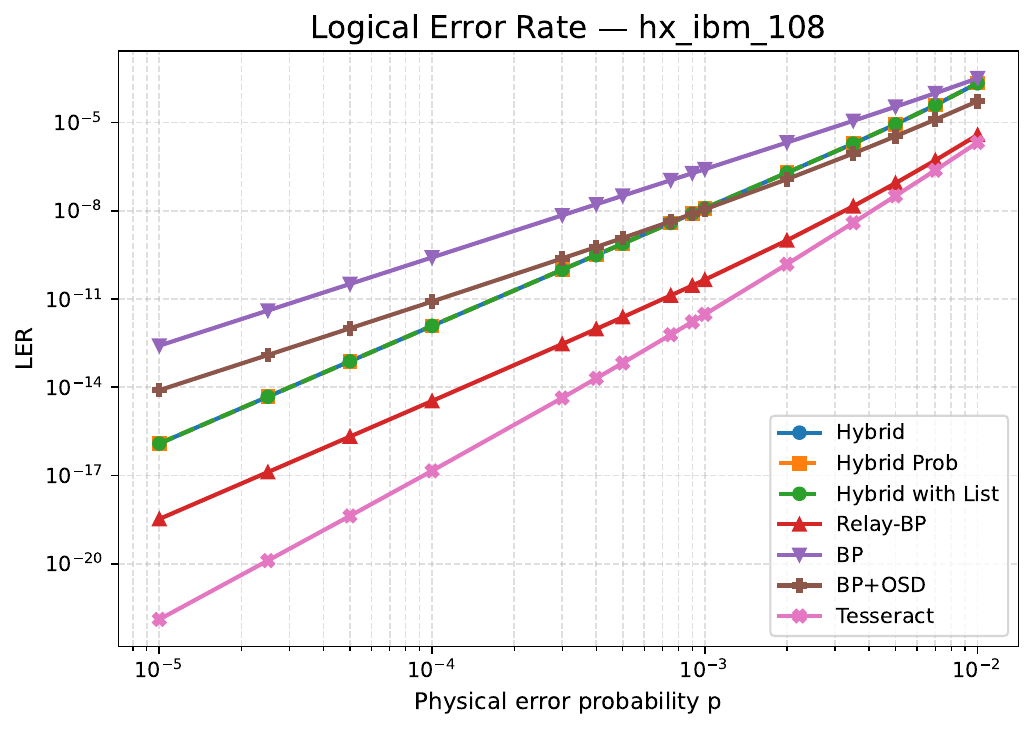}{Bit-flip probability $p^{\mathrm{eff}}_{\mathrm{x}}=\tfrac{2}{3}\,p$}{\textwidth}{19 22 0 23}{4}{LER}{6}
    \end{subfigure}
    \par\vspace{1.1em}
    \begin{subfigure}[t]{0.329\textwidth}
        \centering
        \fgplot{(d) Logical error rate, \texttt{hx\_ibm\_144}}{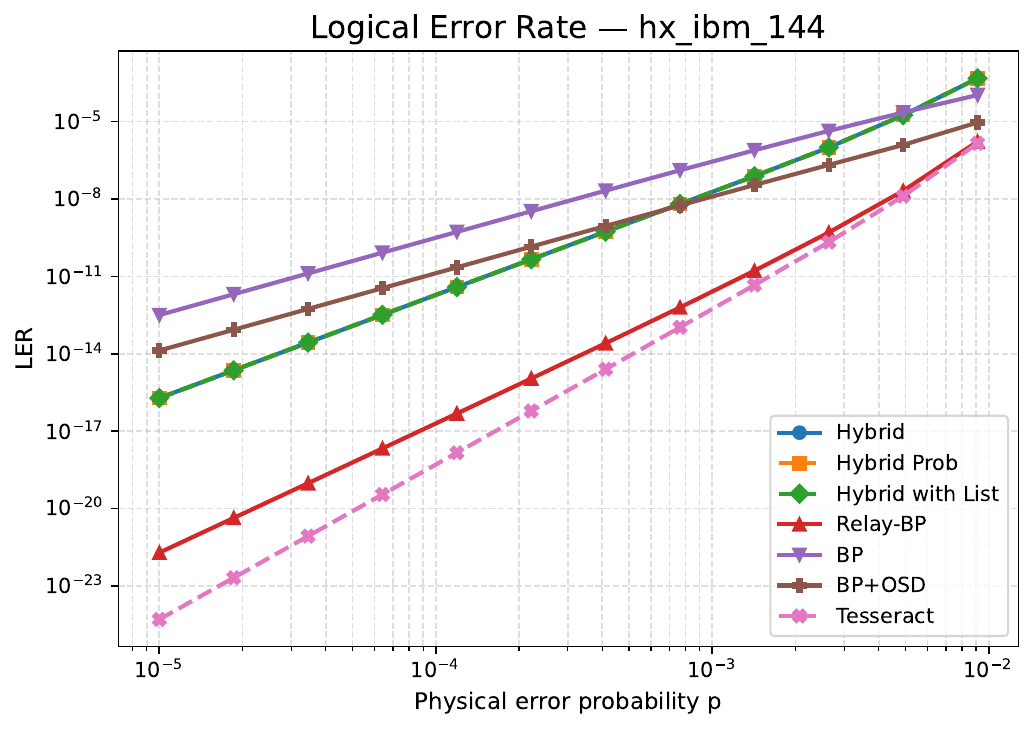}{Bit-flip probability $p^{\mathrm{eff}}_{\mathrm{x}}=\tfrac{2}{3}\,p$}{\textwidth}{19 22 0 23}{4}{LER}{6}
    \end{subfigure}
    \hfill
    \begin{subfigure}[t]{0.329\textwidth}
        \centering
        \fgplot{(e) Logical error rate, \texttt{hx\_ibm\_288}}{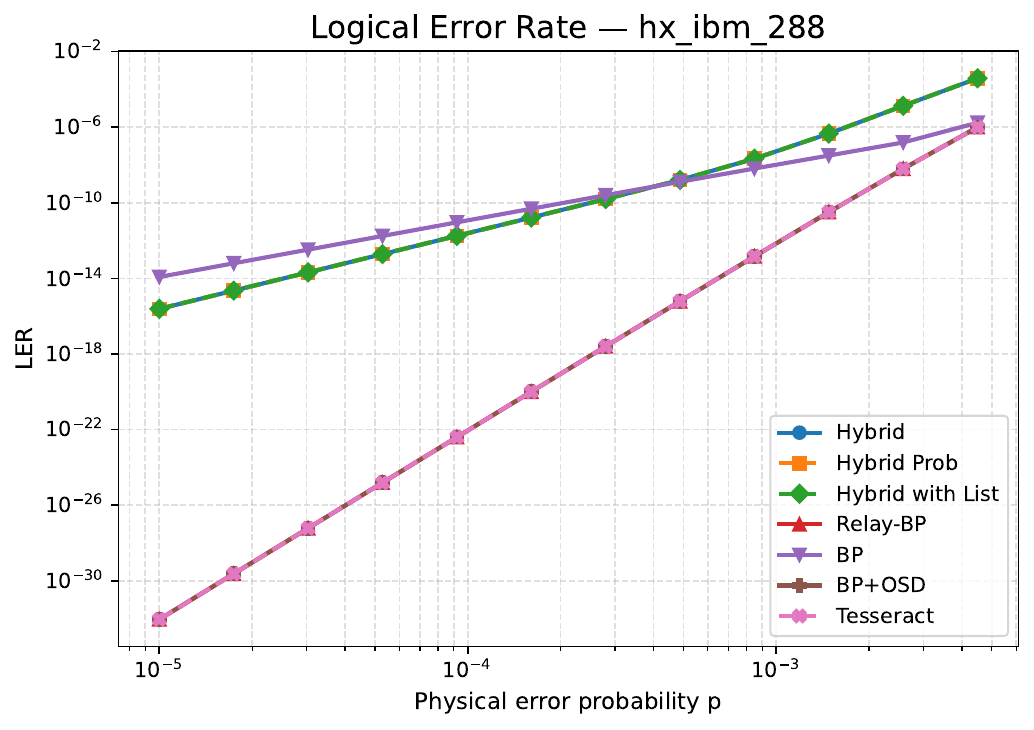}{Bit-flip probability $p^{\mathrm{eff}}_{\mathrm{x}}=\tfrac{2}{3}\,p$}{\textwidth}{19 22 0 23}{4}{LER}{6}
    \end{subfigure}
    \hfill
    \begin{subfigure}[t]{0.329\textwidth}
        \centering
        \fgplot{(f) Logical error rate, \texttt{hx\_ibm\_784}}{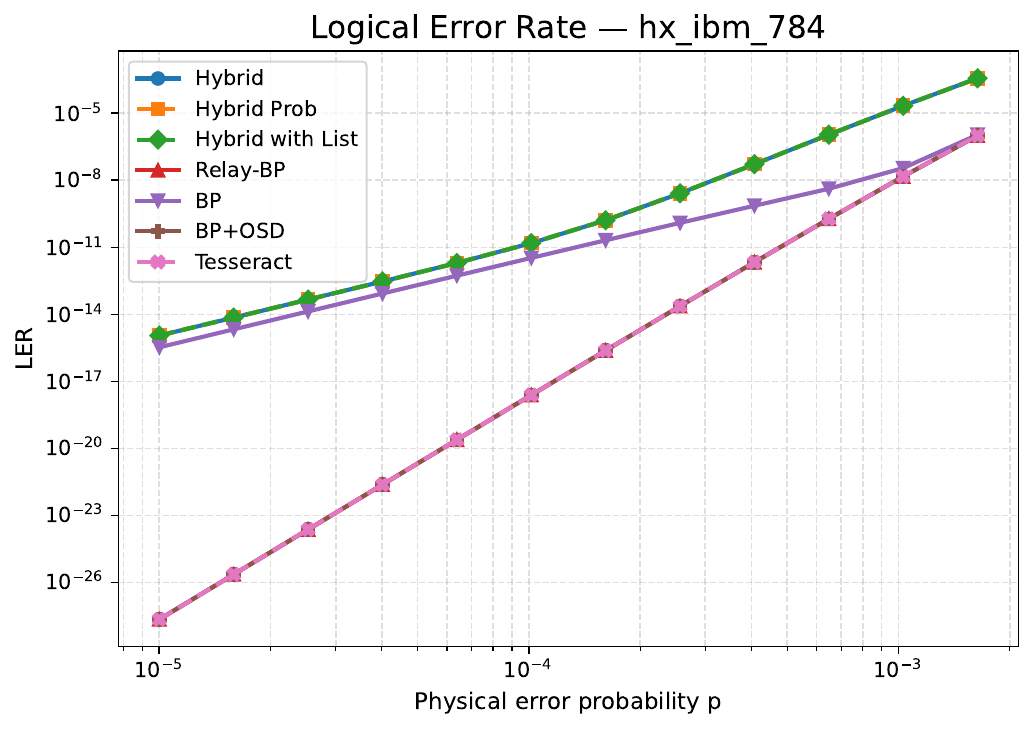}{Bit-flip probability $p^{\mathrm{eff}}_{\mathrm{x}}=\tfrac{2}{3}\,p$}{\textwidth}{19 22 0 23}{4}{LER}{6}
    \end{subfigure}
    \caption{Logical error rate versus effective bit-flip probability $p^{\mathrm{eff}}_{\mathrm{x}}$ under code-capacity noise, comparing the Sieving-GRAND-based decoders (\textit{Hybrid}, \textit{Hybrid Prob}, \textit{Hybrid with List}) with the reference BP-based decoders (\textit{Relay-BP}, \textit{BP}, \textit{BP+OSD}) and the search-based \textit{Tesseract} decoder, using importance sampling: (a) \texttt{hx\_ibm\_72}, full range; (b) \texttt{hx\_ibm\_72}, zoomed view for larger $p^{\mathrm{eff}}_{\mathrm{x}}$; (c) \texttt{hx\_ibm\_108}; (d) \texttt{hx\_ibm\_144}; (e) \texttt{hx\_ibm\_288}; (f) \texttt{hx\_ibm\_784}.}
    \label{fig:ler-all-matrices}
\end{figure*}

Figure~\ref{fig:ler-all-matrices} compares the logical error rate of the Sieving-GRAND-based decoders with the reference BP-family decoders and Tesseract. Tesseract achieves the lowest LER among all decoders for every matrix. For \texttt{hx\_ibm\_72}, both the full probability range and a zoomed view at larger $p^{\mathrm{eff}}_{\mathrm{x}}$ are shown, since this is where the differences between decoding strategies are most visible. For the remaining matrices, the full range is sufficient. The very low LER values at small $p^{\mathrm{eff}}_{\mathrm{x}}$ come from the reconstruction in Eq.~\eqref{eq:ler-reconstruction}, weighted by powers of $p^{\mathrm{eff}}_{\mathrm{x}}$. They do not correspond to failures directly observed at these probabilities.

For \texttt{hx\_ibm\_72} (Fig.~\ref{fig:ler-all-matrices}(a)--(b)), \textit{Hybrid with List} achieves the lowest LER among the Sieving-GRAND variants. This matrix is denser relative to its size than the remaining ones, so the sieving step produces larger active sets and, in turn, more compatible candidates per search. Selecting the most probable one among them therefore has a measurable effect on the LER here, unlike in the sparser and larger matrices. The standard \textit{Hybrid} decoder follows closely. \textit{Hybrid Prob} shows a small degradation, since its phase ordering was optimized for decoding time rather than logical performance. All three Sieving-GRAND variants outperform standard BP and BP+OSD over the tested range.

For \texttt{hx\_ibm\_108} and \texttt{hx\_ibm\_144} (Fig.~\ref{fig:ler-all-matrices}(c)--(d)), the Sieving-GRAND variants remain close to each other and increasingly overlap. They continue to outperform standard BP and BP+OSD across most of the tested range, but the gap to Relay-BP narrows as $p^{\mathrm{eff}}_{\mathrm{x}}$ increases, a first sign of the same effects that dominate for larger matrices. For \texttt{hx\_ibm\_288} and \texttt{hx\_ibm\_784} (Fig.~\ref{fig:ler-all-matrices}(e)--(f)), these effects take over entirely: the Sieving-GRAND-based decoders no longer outperform the BP-based references across the tested probability range. As discussed in Section~\ref{subsec:sieving-limitations}, column ghosting can exclude error positions even within the search weight, and the bounded search up to $w_{\max}=6$ excludes error weights that become increasingly likely as $p^{\mathrm{eff}}_{\mathrm{x}}$ increases. BP and BP+OSD are not subject to either restriction, and their performance degrades more gracefully across the tested range.

\subsection{Decoding Time}
\label{subsec:reconstructed-time}

\begin{figure*}[!t]
    \centering
    \begin{subfigure}[b]{0.329\textwidth}
        \centering
        \fgplot{(a) Decoding time, \texttt{hx\_ibm\_72}}{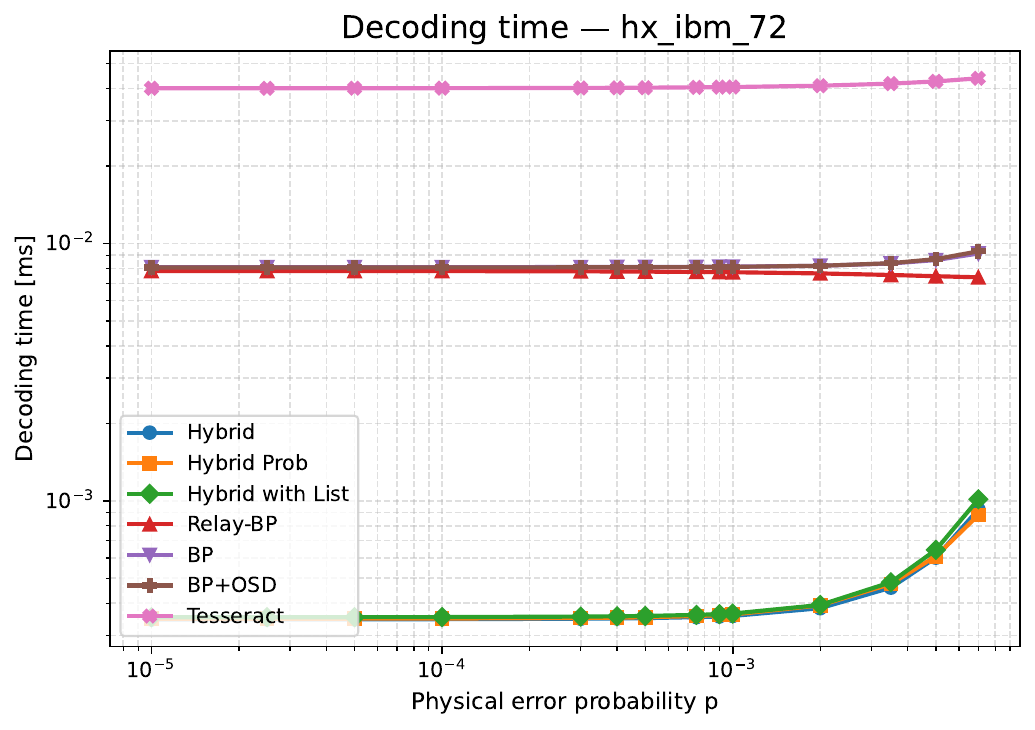}{Bit-flip probability $p^{\mathrm{eff}}_{\mathrm{x}}=\tfrac{2}{3}\,p$}{\textwidth}{19 22 0 23}{4}{Decoding time (ms)}{6}
    \end{subfigure}
    \hfill
    \begin{subfigure}[b]{0.329\textwidth}
        \centering
        \fgplot{(b) Decoding time, \texttt{hx\_ibm\_108}}{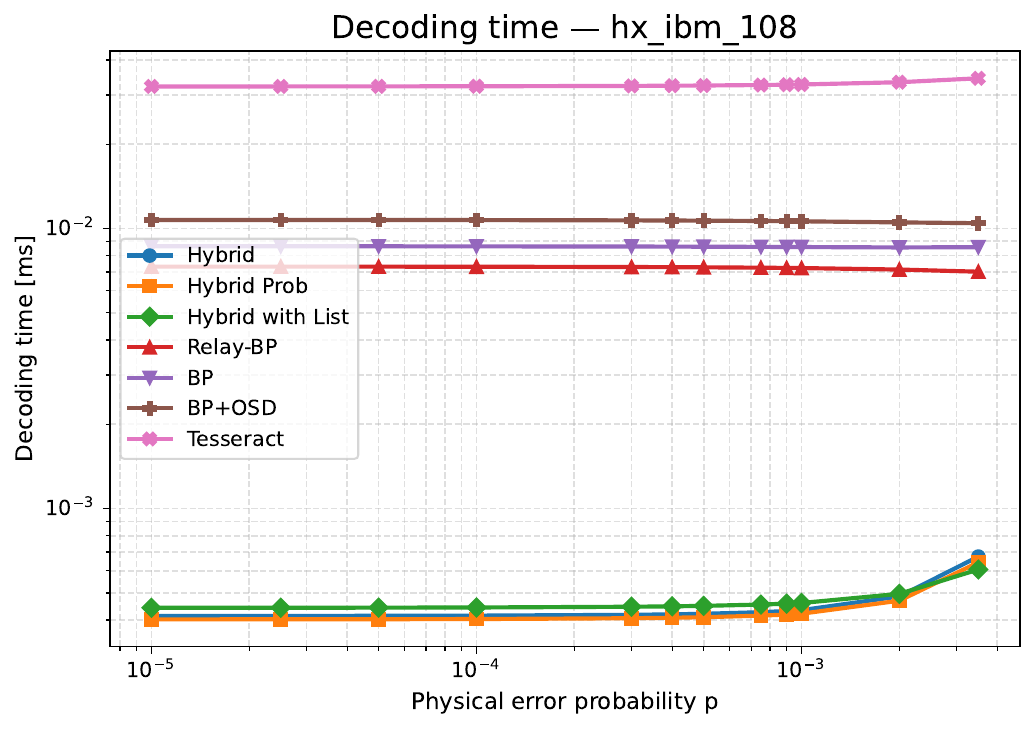}{Bit-flip probability $p^{\mathrm{eff}}_{\mathrm{x}}=\tfrac{2}{3}\,p$}{\textwidth}{19 22 0 23}{4}{Decoding time (ms)}{6}
    \end{subfigure}
    \hfill
    \begin{subfigure}[b]{0.329\textwidth}
        \centering
        \fgplot{(c) Decoding time, \texttt{hx\_ibm\_144}}{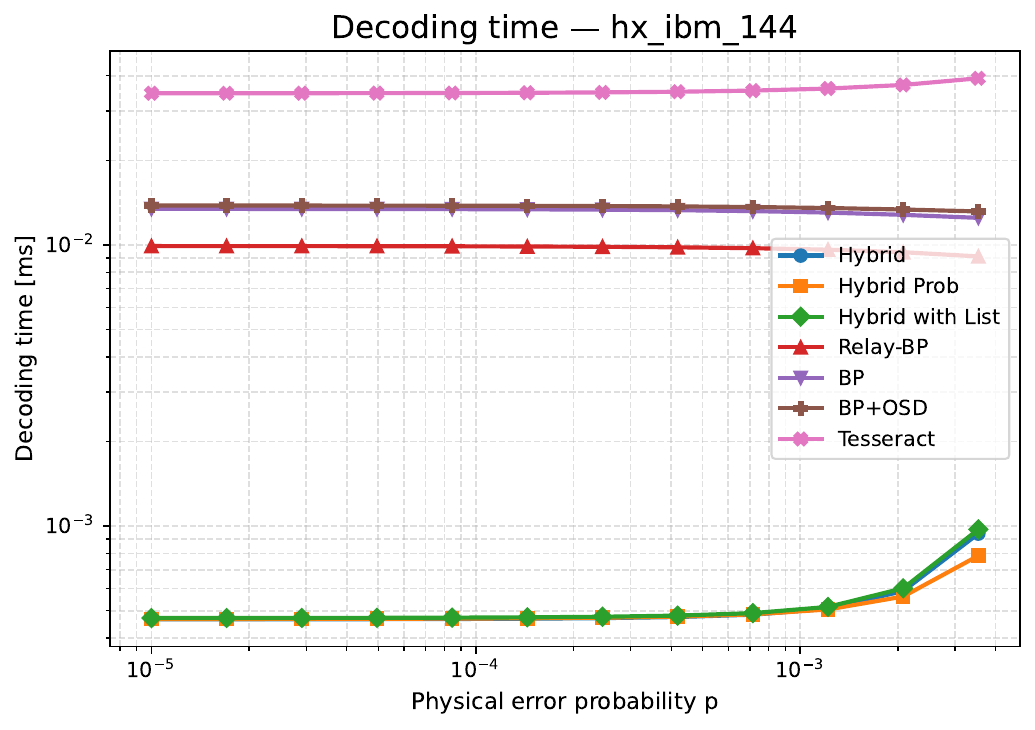}{Bit-flip probability $p^{\mathrm{eff}}_{\mathrm{x}}=\tfrac{2}{3}\,p$}{\textwidth}{19 22 0 23}{4}{Decoding time (ms)}{6}
    \end{subfigure}
    \par\vspace{1.1em}
    \begin{subfigure}[b]{0.33\textwidth}
        \centering
        \fgplot{(d) Decoding time, \texttt{hx\_ibm\_288}}{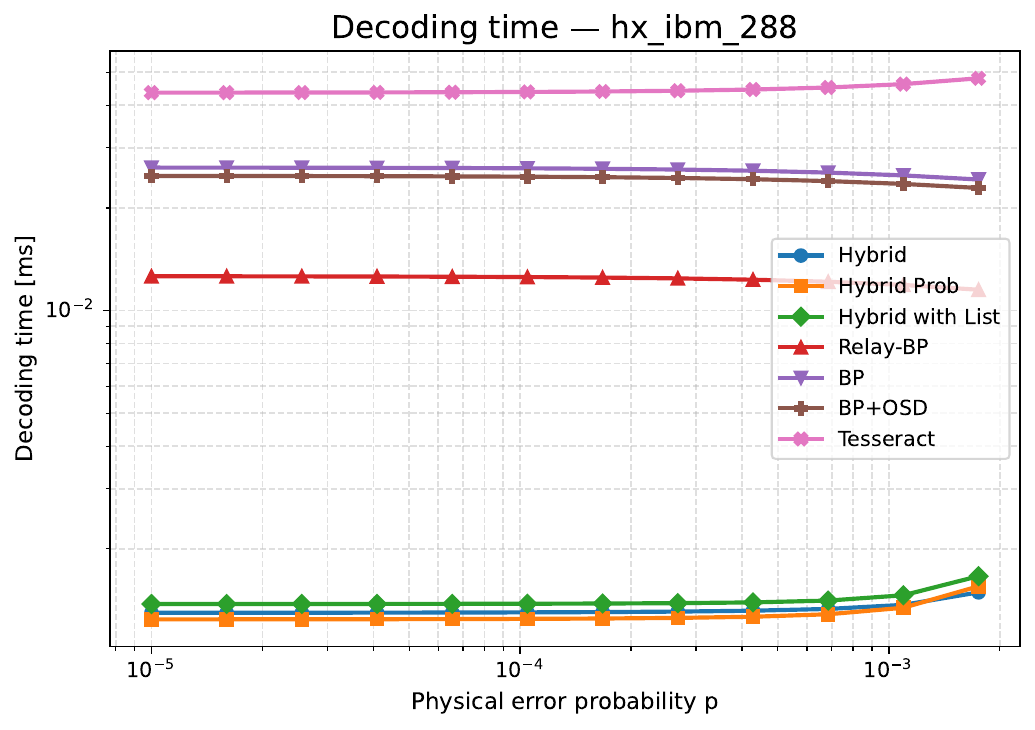}{Bit-flip probability $p^{\mathrm{eff}}_{\mathrm{x}}=\tfrac{2}{3}\,p$}{\textwidth}{19 22 0 23}{4}{Decoding time (ms)}{6}
    \end{subfigure}
    \hspace{0.3cm}
    \begin{subfigure}[b]{0.33\textwidth}
        \centering
        \fgplot{(e) Decoding time, \texttt{hx\_ibm\_784}}{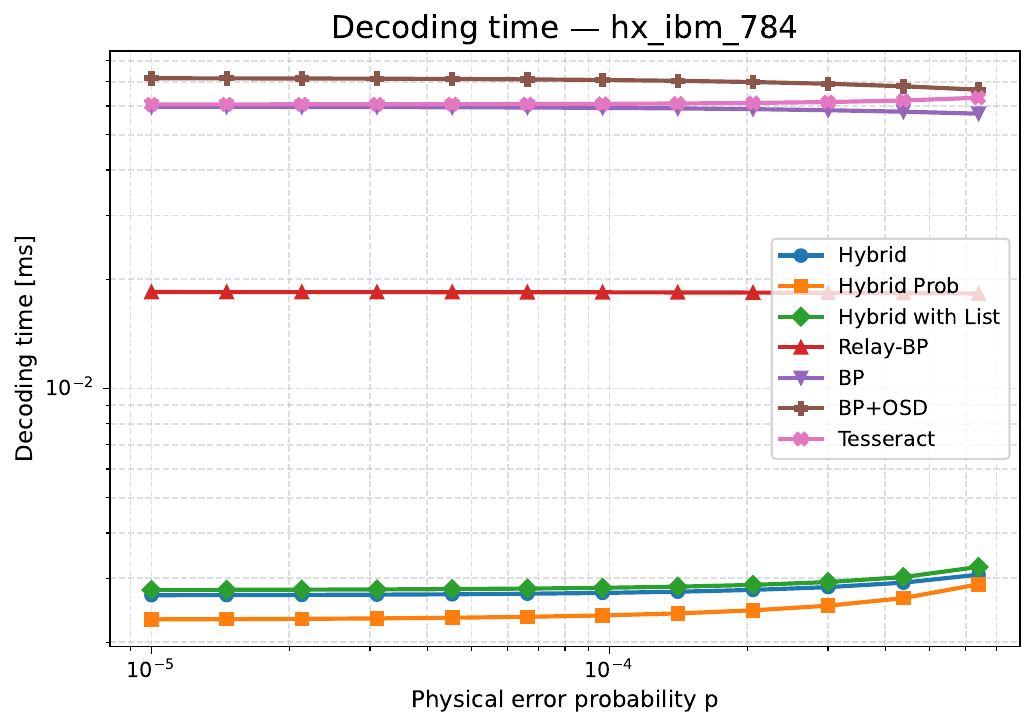}{Bit-flip probability $p^{\mathrm{eff}}_{\mathrm{x}}=\tfrac{2}{3}\,p$}{\textwidth}{19 22 0 23}{4}{Decoding time (ms)}{6}
    \end{subfigure}
    \caption{Decoding time versus effective bit-flip probability $p^{\mathrm{eff}}_{\mathrm{x}}$ under code-capacity noise, comparing the Sieving-GRAND-based decoders (\textit{Hybrid}, \textit{Hybrid Prob}, \textit{Hybrid with List}) with the reference BP-based decoders (\textit{Relay-BP}, \textit{BP}, \textit{BP+OSD}) and the search-based \textit{Tesseract} decoder, using importance sampling: (a) \texttt{hx\_ibm\_72}; (b) \texttt{hx\_ibm\_108}; (c) \texttt{hx\_ibm\_144}; (d) \texttt{hx\_ibm\_288}; (e) \texttt{hx\_ibm\_784}.}
    \label{fig:time-all-matrices}
\end{figure*}

Figure~\ref{fig:time-all-matrices} compares the decoding time of the Sieving-GRAND-based decoders with the reference BP-family decoders and Tesseract, for all five matrices considered. Across all matrices, \textit{Hybrid Prob} is consistently the fastest Sieving-GRAND variant, reflecting its early exit mechanism. \textit{Hybrid with List} is consistently the slowest, due to the additional candidate comparison step, though the difference remains small relative to the gap to the reference decoders. Standard \textit{Hybrid} falls between the two. More importantly, all three Sieving-GRAND variants achieve substantially lower decoding times than the reference decoders across every matrix and probability tested, with the reduction reaching up to two orders of magnitude. Tesseract is the slowest reference decoder, except for \texttt{hx\_ibm\_784}, where it is comparable to BP and BP+OSD. The speed advantage of the Sieving-GRAND variants holds even for \texttt{hx\_ibm\_288} and \texttt{hx\_ibm\_784}: although the bounded search limits their logical performance relative to Relay-BP, as shown in Section~\ref{subsec:reconstructed-ler}, the decoding time advantage is unaffected by this limitation.

GPU-accelerated BP for the same five qLDPC codes was previously investigated in \cite{Asilomar_2025}, reporting average decoding latencies between 23.3 and 43.7~$\mu s$ on an NVIDIA RTX 4090. While equivalent CPU and GPU implementations of BP are expected to achieve the same LER, the reported latencies correspond to ten fixed iterations, without characterization by error weight or convergence. Unlike that work, which focuses on GPU acceleration, the present work characterizes both decoding latency and logical error performance under different noise conditions. Nevertheless, differences in iteration limits, computational
workloads, and GPU architectures make the reported latencies
an indicative reference rather than a direct benchmark.

\subsection{Discussion}
\label{subsec:discussion-cc}

The code-capacity results reveal a consistent trade-off between decoding speed and logical performance. The speed advantage follows directly from the massively parallel candidate search described in Section~\ref{sec:gpu_implementation}, and holds regardless of matrix size or physical error probability. Logical performance, in contrast, is occasionally limited by column ghosting and by the bounded search inherent to any search-based decoder, both of which can exclude the true error from the candidates tested. The comparison with Tesseract shows this trade-off between two search-based decoders. Tesseract reaches a lower LER through a sequential search that is not bounded in weight, while Sieving-GRAND bounds its search to keep it parallel, at a much lower decoding time. The proposed decoder is therefore best interpreted as a low-latency and bounded-search decoder, not as a general replacement for iterative decoders. Its main advantage is speed and its main limitation is robustness at higher noise levels. Widening the operating range without sacrificing this speed advantage requires a more efficient pruning strategy, capable of reliably searching up to a larger $w_{\max}$, and is left for future work.

\section{Performance on the Circuit-Level Noise Model}
\label{sec:cln-results}

\subsection{Logical Error Rate}

\begin{figure}[!ht]
    \centering
    \fgplot{Logical error rate}{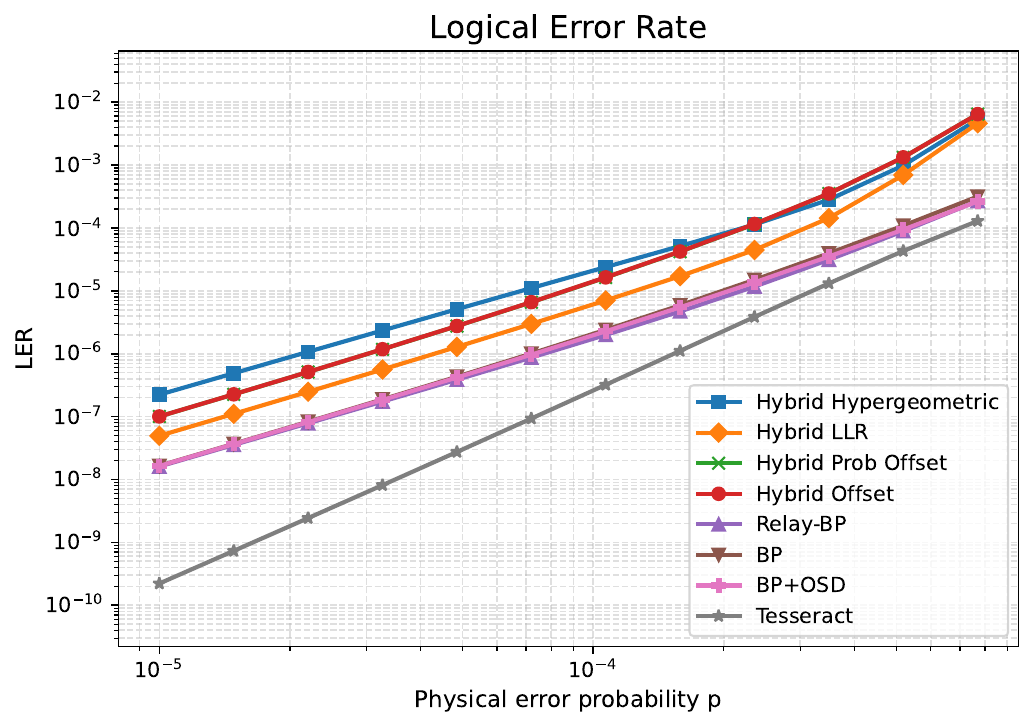}{Physical error probability $p$}{\columnwidth}{19 22 0 23}{6}{LER}{6}
    \caption{Circuit-level noise LER comparison between the implemented Sieving-GRAND-based decoders, the reference BP-based decoders, and Tesseract. The \textit{Hybrid Offset} and \textit{Hybrid Prob Offset} curves overlap.}
    \label{fig:cln_ler}
\end{figure}

Fig.~\ref{fig:cln_ler} compares the LER of the implemented Sieving-GRAND-based decoders with the BP-family decoders and Tesseract under circuit-level noise. \textit{Hybrid Offset} and \textit{Hybrid Prob Offset} overlap across the tested range, since phase ordering changes only the order of the search and not the active sets. The selection criterion, in contrast, has a clear effect on the LER. \textit{Hybrid LLR} achieves the lowest LER among the Sieving-GRAND-based decoders, about half that of the offset-based decoders at low $p$. \textit{Hybrid Hypergeometric} has the highest LER at low $p$, about twice that of the offset-based decoders, and only approaches them for $p$ above $2\times10^{-4}$. This agrees with Section~\ref{sec:s_grand}. $T_j$ does not penalize the unmatched 1s of each column, while $L_j$ uses both the matched and the unmatched 1s, as well as the prior probability of each fault.

All Sieving-GRAND-based decoders show a higher LER than the BP-based references, and the gap grows with $p$. At $p=10^{-5}$, \textit{Hybrid LLR} is about three times above BP, while at the highest $p$ the difference exceeds one order of magnitude. This contrasts with the code-capacity results, where the proposed decoders were competitive with, and in some cases outperformed, the BP baselines. Tesseract achieves the lowest LER of all decoders, about two orders of magnitude below the BP-based decoders at $p=10^{-5}$, with the gap narrowing to about a factor of two at the highest $p$.

This degradation is primarily attributable to unresolved decoding attempts (\textit{not found}) rather than logical failures, which remain comparatively rare. It is caused by the reduced selectivity of the sieving stage under $\mathbf{H}^{\mathrm{dem}}$, whose irregular structure is only partially compensated by the selection criteria introduced in Section~\ref{sec:irregular_matrices}. With the offset correction, columns with low syndrome overlap but high offset may enter the active set ahead of more relevant positions with higher overlap. The ordering by $L_j$ reduces this effect, which explains the lower LER of \textit{Hybrid LLR}. However, the positions of the true error are not always among the 99 columns with the highest $L_j$, in which case the error cannot be found. As $p$ increases, higher-weight fault events become more likely, and these are more likely to fall outside the bounded search region, causing the LER to grow faster than for the BP-based decoders.

\subsection{Decoding Time}

\begin{figure}[!ht]
    \centering
    \fgplot{Decoding time}{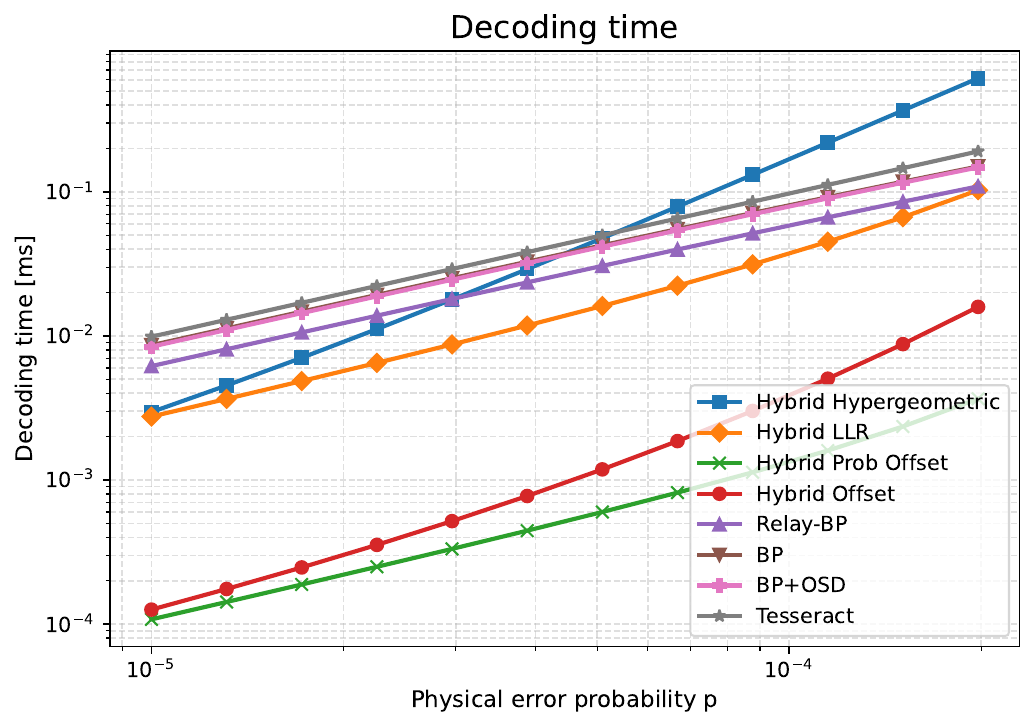}{Physical error probability $p$}{\columnwidth}{19 22 0 23}{6}{Decoding time (ms)}{6}
    \caption{Circuit-level noise decoding time comparison between the implemented Sieving-GRAND-based decoders, the reference BP-based decoders, and Tesseract.}
    \label{fig:cln_time}
\end{figure}

Fig.~\ref{fig:cln_time} compares the mean decoding time of the implemented decoders with the BP-family decoders and Tesseract under circuit-level noise. \textit{Hybrid Prob Offset} achieves the lowest decoding time, followed by \textit{Hybrid Offset}. Both remain one to two orders of magnitude below the BP-based decoders across the tested range, consistent with the code-capacity results. \textit{Hybrid LLR} is about one order of magnitude slower than the offset-based decoders. This is caused by the discretization of $L_j$ in \eqref{eq:llr_levels}. The thresholds $\lambda(l)$ are finer than the unit decrement of $w_\text{th}$, so the active set often grows by only a few columns from one iteration to the next. Each of these iterations requires a new search, and a new kernel launch when the search runs on the GPU. \textit{Hybrid LLR} nevertheless remains below the BP-family decoders across the tested range and close to Relay-BP at the highest $p$. The decoding time of \textit{Hybrid Hypergeometric} grows fastest with $p$ and exceeds that of the BP-based decoders for $p$ above $5\times10^{-5}$. Tesseract is the slowest reference decoder across the tested range. The offset-based decoders are one to two orders of magnitude faster than Tesseract, and \textit{Hybrid LLR} is between two and four times faster.

Under circuit-level noise, the choice of selection criterion is therefore a trade-off between LER and decoding time. The offset-based decoders are the fastest, while \textit{Hybrid LLR} reduces the LER at a higher decoding time, which is still below that of the BP-based decoders and Tesseract. A coarser discretization of $L_j$ would reduce the number of iterations and is left for future work.

\section{Conclusion}
We presented a GPU-accelerated implementation of Sieving-GRAND for decoding qLDPC codes, evaluated on IBM's bivariate bicycle codes under both code-capacity and circuit-level noise. 
Under code-capacity noise, the proposed decoders reach logical error rates competitive with those of the BP-based reference decoders and, in some cases, lower, while decoding up to two orders of magnitude faster. The search-based Tesseract decoder achieves the lowest logical error rate but is one to two orders of magnitude slower than Sieving-GRAND. The main limitation is the bounded search depth: for the larger matrices at higher error probabilities, the true error increasingly falls outside the search space, and logical performance drops below that of the BP-based references, which are not restricted to a fixed search weight.

To handle circuit-level noise, we extended the column-scoring rule to the irregular detector error model, with an offset correction and with a criterion based on a likelihood ratio. The offset-based decoders retain a speed advantage of around one to two orders of magnitude, but with a higher logical error rate than the BP-based references. The likelihood ratio criterion reduces this gap at a higher decoding time that remains below that of the BP-based references. As under code-capacity noise, Tesseract achieves the lowest logical error rate, at a decoding time one to two orders of magnitude above that of the offset-based decoders. In all cases, the performance gap is dominated by unresolved decoding attempts and stems from the reduced selectivity of the pruning stage on the irregular detector error model.

The circuit-level adaptation therefore gains speed at the cost of a higher logical error rate. Several directions could narrow this gap. A coarser discretization of the likelihood ratio would reduce the number of iterations and the decoding time. Running several searches in sequence could reach higher-weight errors and recover errors missed in the first pass. Real-time decoding of a quantum computer also requires splitting the syndrome history into windows that are decoded separately and then combined, so pairing Sieving-GRAND with window decoding will be necessary for a truly real-time decoder. Overall, these results position GPU-accelerated Sieving-GRAND as a practical low-latency decoder for qLDPC codes and a promising foundation for faster search-based decoding.

\appendices
\section{Derivation of the Fixed-Weight Sampling Distribution}
\label{app:cln-derivation}

Equation~\eqref{eq:poisson-binomial} can be rewritten exactly. Multiplying and dividing each $p_j$ by $1-p_j$ inside the product over $\mathcal{S}$,
\begin{equation}
    P(W=w)=\left[\prod_j(1-p_j)\right]e_w(o), \qquad o_j = \frac{p_j}{1-p_j},
    \label{eq:poisson-binomial-odds-final}
\end{equation}
\noindent since the bracketed prefactor combines $j\in \mathcal{S}$ and $j\notin \mathcal{S}$ into a product over all fault events, and no longer depends on $\mathcal{S}$. The same prefactor appears in the probability of a single combination $\mathcal{S}$ occurring exactly, so it cancels in the conditional probability of $\mathcal{S}$ given $W=w$:
\begin{equation}
    P(\mathcal{S}\mid W=w) = \frac{\prod_{j\in \mathcal{S}}o_j}{e_w(o)}.
    \label{eq:cln-conditional-exact}
\end{equation}

Under the linear scaling $p_j=c_jp$,

\begin{equation}
    o_j = \frac{c_j \cdot p}{1-c_j \cdot p}
\end{equation}

\noindent still depends on $p$, and does so differently for each fault event, since each has its own $c_j$. Which combinations $\mathcal{S}$ are most likely at a given weight $w$ therefore changes with $p$ under the exact expression, so patterns sampled to be representative at one value of $p$ are not representative at another.

Approximating $1-p_j\approx1$ gives $o_j\approx c_jp$. Substituting into Equations~\eqref{eq:poisson-binomial-odds-final} and~\eqref{eq:cln-conditional-exact}, the factor $p^w$ appears in both the numerator and denominator of the conditional probability and cancels:
\begin{equation}
    P(\mathcal{S}\mid W=w) \approx \frac{\prod_{j\in \mathcal{S}}c_j}{e_w(c)}.
\end{equation}
\noindent It does not cancel in $P(W=w\mid p)$, which is what allows this quantity to still depend on $p$ while $e_w(c)$ is computed once and reused for every value of $p$.

Fixed-weight patterns can therefore be sampled once, independently of $p$, with $P(W=w\mid p)$ recovered from Equation~\eqref{eq:cln-weight-prob} without resampling. This is not possible under the exact expression, where both $P(\mathcal{S}\mid W=w)$ and $P(W=w\mid p)$ depend on $p$ in a way that cannot be separated out, requiring new patterns to be sampled and simulated at every value of $p$. The approximation was chosen for this reason: it makes importance sampling feasible across the full range of $p$. It is accurate to first order in $p_j$, and its error is systematic across decoders evaluated on the same detector error model, so the gaps observed between decoders are preserved even though absolute logical error rate values carry this approximation.

\section{Sampling Details for Code-Capacity Experiments}
\label{app:sampling-cc}

We use importance sampling to compute a quantity $g$ as a function of the error probability $p$ from its distribution over the error weight $w$, which is given exactly by
\begin{align}
g_{\rm exact}(p)&=\sum_{w=0}^{+\infty} P(w\mid p)\, g(w) \\
&=\sum_{w=0}^{w_{\rm trunc}} P(w\mid p)\,g(w) +\sum_{w=w_{\rm trunc}+1}^{+\infty} P(w\mid p)\,g(w),
\end{align}
where $w_{\rm trunc}$ is our truncation parameter. For the LER, since $0\le{\rm LER}(w)\le1$, we can bound
\begin{align}
{\rm LER}_{\rm estimated}(p)\le{\rm LER}_{\rm exact}(p)\le {\rm LER}_{\rm estimated}(p)+\phi(p),
\end{align}
where $\phi(p)$ is the floor, defined as
\begin{align}
\phi(p)=\sum_{w=w_{\rm trunc}+1}^{+\infty} P(w\mid p).
\end{align}
Logical error rates below this floor cannot be accurately estimated. In practice, we want the floor to lie two to three orders of magnitude below the logical error rate we wish to measure. A second metric of interest is the maximum valid probability $p_{\max}$, defined as the value of $p$ at which the floor $\phi(p)$ reaches the tolerance $\varepsilon$.

\begin{table}[!ht]
    \centering
    \caption{Sampling coverage for each qLDPC matrix and error weight in the code-capacity experiments.}
    \label{tab:coverage-sampling}
    \resizebox{\columnwidth}{!}{
        \begin{tabular}{ccccccc}
        \hline
        \textbf{H Matrix}  & \textbf{Weight 1} & \textbf{Weight 2} & \textbf{Weight 3} & \textbf{Weight 4} & \textbf{Weight 5} \\
        \hline
        \texttt{hx\_ibm\_72}    & 72  & 2556  & 59639  & 115000 & 125000 \\
        \texttt{hx\_ibm\_108}   & 108 & 5777  & 154000 & 161000 & 175000 \\
        \texttt{hx\_ibm\_144}   & 144 & 10296 & 220000 & 230000 & 250000 \\
        \texttt{hx\_ibm\_288}   & 288 & 41327 & 330000 & 345000 & 375000 \\
        \texttt{hx\_ibm\_784}   & 784 & 80000 & 440000 & 460000 & 500000 \\
        \hline
        \end{tabular}
    }
    \par\vspace{16pt}
    \begin{tabular}{ccccc}
        \hline
        \textbf{H Matrix} & \textbf{Weight 6} & \textbf{Weight 7} & \textbf{Weight 8} & \textbf{Weight 9} \\
        \hline
        \texttt{hx\_ibm\_72}  & 197733 & 50000 & --    & --    \\
        \texttt{hx\_ibm\_108} & 204115 & 50000 & 40000 & 40000 \\
        \texttt{hx\_ibm\_144} & 289560 & 40000 & 30000 & 20000 \\
        \texttt{hx\_ibm\_288} & 408385 & 40000 & 30000 & 20000 \\
        \texttt{hx\_ibm\_784} & 519216 & 20000 & 10000 & 10000 \\
        \hline
    \end{tabular}
\end{table}

\begin{table}[!ht]
    \centering
    \caption{Truncation weights and corresponding maximum valid probabilities for $\mathrm{LER}(p^{\mathrm{eff}}_{\mathrm{x}})$, where $p^{\mathrm{eff}}_{\mathrm{x},\max}$ is the probability at which the floor $\phi(p)$ reaches the tolerance $\varepsilon=10^{-6}$. The columns $\phi(10^{-5})$ and $\phi(10^{-2})$ report the floor at the two endpoints of the simulated $p^{\mathrm{eff}}_{\mathrm{x}}$ range.}
    \label{tab:truncation-range-ler}
    \resizebox{\columnwidth}{!}{%
    \begin{tabular}{ccccc}
        \hline
        \textbf{H Matrix} & \textbf{$w_{\mathrm{trunc}}$} & \textbf{$p^{\mathrm{eff}}_{\mathrm{x},\max}$} & \textbf{$\phi(10^{-5})$} & \textbf{$\phi(10^{-2})$} \\
        \hline
        \texttt{hx\_ibm\_72}  & 7 & $1.05\times10^{-2}$ & $1.2\times10^{-30}$ & $6.8\times10^{-7}$ \\
        \texttt{hx\_ibm\_108} & 9 & $1.23\times10^{-2}$ & $3.9\times10^{-37}$ & $1.6\times10^{-7}$ \\
        \texttt{hx\_ibm\_144} & 9 & $9.11\times10^{-3}$ & $7.7\times10^{-36}$ & $2.3\times10^{-6}$ \\
        \texttt{hx\_ibm\_288} & 9 & $4.49\times10^{-3}$ & $9.2\times10^{-33}$ & $7.5\times10^{-4}$ \\
        \texttt{hx\_ibm\_784} & 9 & $1.64\times10^{-3}$ & $2.3\times10^{-28}$ & $2.6\times10^{-1}$ \\
        \hline
    \end{tabular}%
    }
\end{table}

\begin{table}[!ht]
    \centering
    \caption{Truncation weights and corresponding maximum valid probabilities for $\tau(p^{\mathrm{eff}}_{\mathrm{x}})$, where $p^{\mathrm{eff}}_{\mathrm{x},\max}$ is the probability at which the floor $\phi(p)$ reaches the tolerance $\varepsilon=10^{-6}$.}
    \label{tab:truncation-range-time}
    \begin{tabular}{ccc}
        \hline
        \textbf{H Matrix} & \textbf{$w_{\mathrm{trunc}}$} & \textbf{$p^{\mathrm{eff}}_{\mathrm{x},\max}$} \\
        \hline
        \texttt{hx\_ibm\_72}  & 6 & $7.22\times10^{-3}$ \\
        \texttt{hx\_ibm\_108} & 6 & $4.75\times10^{-3}$ \\
        \texttt{hx\_ibm\_144} & 6 & $3.54\times10^{-3}$ \\
        \texttt{hx\_ibm\_288} & 6 & $1.75\times10^{-3}$ \\
        \texttt{hx\_ibm\_784} & 6 & $6.40\times10^{-4}$ \\
        \hline
    \end{tabular}
\end{table}

\section{Phase Ordering in Hybrid Prob}
\label{app:phase-ordering}
 
In \textit{Hybrid Prob}, the candidate weights are split into two phases, weights 1 to 5 and weight 6. The active set sizes are divided into ranges. For each range, the decoding statistics of previous \textit{Hybrid} executions give the probability that the solution is found in each phase. For a new shot, the range is selected from $|\mathcal{P}^{(l)}|$, and the two phases are searched in decreasing order of that probability. The search stops as soon as a compatible candidate is found. When the weight-6 phase is searched first, a weight-6 candidate can be returned before a lower-weight one is tested. This explains the small loss in LER of \textit{Hybrid Prob} relative to \textit{Hybrid} in Section~\ref{subsec:reconstructed-ler}.

\section{Sampling Details for Circuit-Level Experiments}
\label{app:sampling-cln}

\begin{table}[!ht]
    \centering
    \small
    \caption{Number of fixed-weight error patterns generated for the circuit-level experiments (hx\_ibm\_72).}
    \label{tab:cln-coverage}
    \begin{tabular}{cc}
        \hline
        \textbf{Weight} & \textbf{Number of patterns} \\
        \hline
            1  & 2664 \\
            2  & 100000 \\
            3  & 150000 \\
            4  & 200000 \\
            5  & 250000 \\
            6  & 250000 \\
            7  & 50000 \\
            8  & 30000 \\
            9  & 30000 \\
            10 & 20000 \\
            11 & 20000 \\
        \hline
        \textbf{Total} & 1102664 \\
        \hline
        \end{tabular}
\end{table}

\begin{table}[!ht]
    \centering
    \caption{Truncation weights and corresponding maximum valid probabilities for $\mathrm{LER}(p)$ and $\tau(p)$ with $\varepsilon=10^{-6}$.}
    \label{tab:cln-truncation}
    \begin{tabular}{cccc}
        \hline
        \multicolumn{2}{c}{\textbf{$\mathrm{LER}(p)$}}
        & \multicolumn{2}{c}{\textbf{$\tau(p)$}} \\
        \cline{1-2} \cline{3-4}
        \textbf{$w_{\mathrm{trunc}}$} & \textbf{$p_{\max}$}
        & \textbf{$w_{\mathrm{trunc}}$} & \textbf{$p_{\max}$} \\
        \hline
        11 & $p_{\max}=7.71\times10^{-4}$ & 6 & $p_{\max}=1.98\times10^{-4}$ \\
        \hline
    \end{tabular}
\end{table}

\begin{figure*}[!t]
    \centering
    \includegraphics[width=\textwidth]{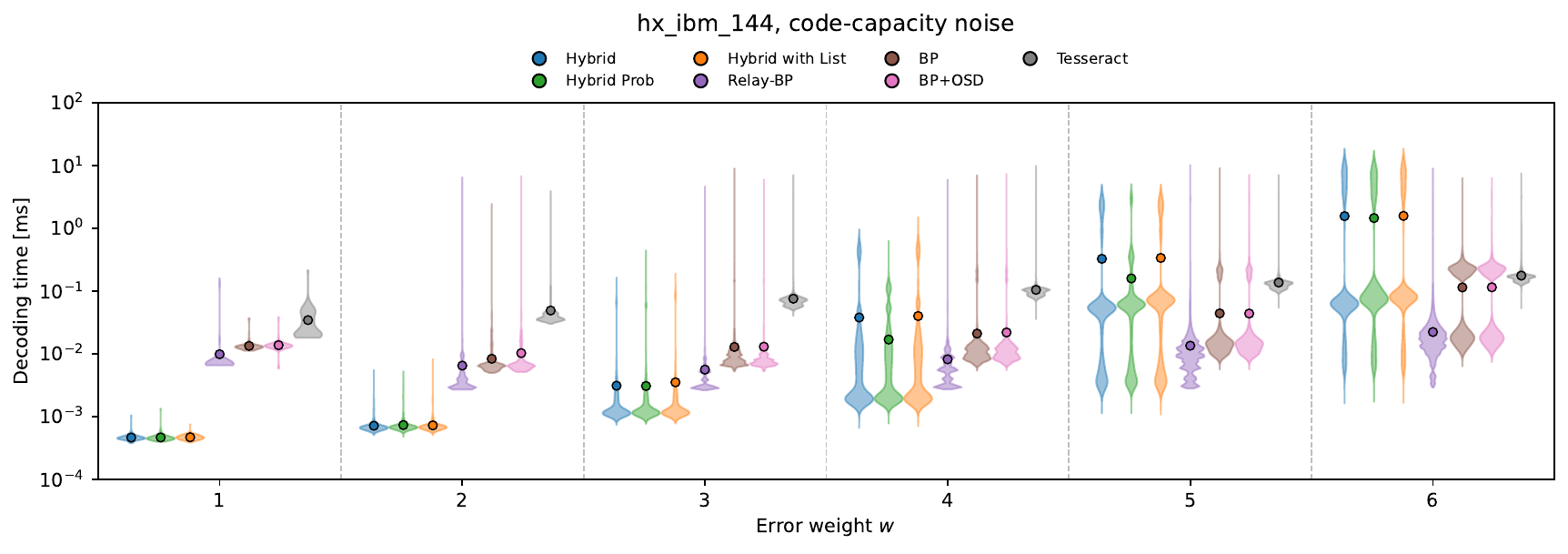}
    \caption{Distribution of the decoding time per shot for \texttt{hx\_ibm\_144} under code-capacity noise, per error weight $w$. Circles mark the mean.}
    \label{fig:violin_cc}
\end{figure*}

\begin{figure*}[!t]
    \centering
    \includegraphics[width=\textwidth]{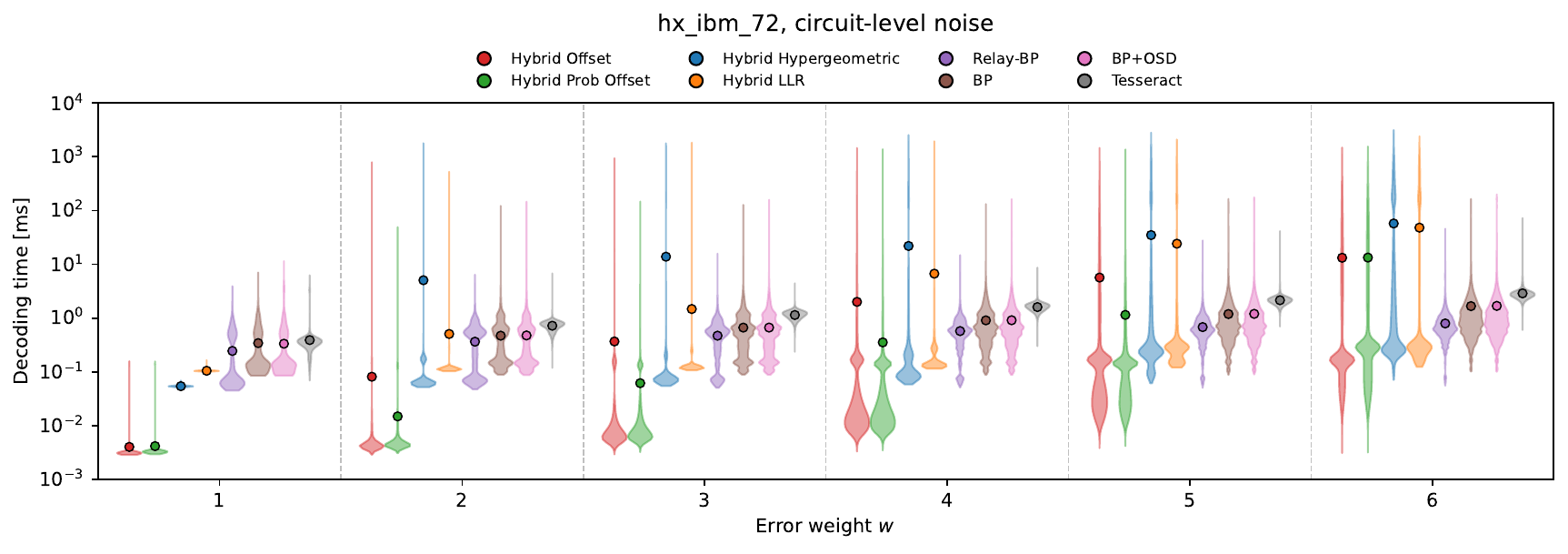}
    \caption{Distribution of the decoding time per shot for \texttt{hx\_ibm\_72} under circuit-level noise, per error weight $w$. Circles mark the mean.}
    \label{fig:violin_cln}
\end{figure*}

\section{Distribution of the Decoding Time}
\label{app:time-distribution}

Figures~\ref{fig:violin_cc} and~\ref{fig:violin_cln} show the distribution of the decoding time per shot for each error weight $w$ and decoder, for \texttt{hx\_ibm\_144} under code-capacity noise and for \texttt{hx\_ibm\_72} under circuit-level noise. Since the patterns are sampled at fixed weights, the distributions are shown per weight rather than per physical error probability. The circle marks the mean decoding time.

For the Sieving-GRAND-based decoders, most shots are decoded well below the BP-based decoders at every weight. As $w$ grows, the distribution develops a long tail, caused by shots that require larger active sets or are not found within the search budget. This tail pulls the mean above the bulk of the distribution, and for $w=6$ under code-capacity noise, the mean exceeds that of the BP-based decoders, although most shots remain faster. Tesseract shows a narrow distribution at every weight.


\end{document}